\documentclass[lettersize,journal]{IEEEtran}
\usepackage{amsmath,amsfonts}
\usepackage{algorithmic}
\usepackage{algorithm}
\usepackage{array}
\usepackage{textcomp}
\usepackage{stfloats}
\usepackage{verbatim}
\usepackage{graphicx}
\usepackage{cite}
\usepackage{booktabs}
\usepackage{tabularx}
\usepackage{multirow}
\usepackage{url}
\usepackage{xcolor}
\usepackage{enumitem}
\usepackage{xspace}
\usepackage{listings}
\usepackage{inconsolata}
\usepackage{amssymb}
\usepackage{soul}
\usepackage{lettrine}
\usepackage{hyperref}
\hypersetup{ 
    colorlinks=false, 
    linkbordercolor={1 0 0},  
    citebordercolor={0 1 0},   
    urlbordercolor={0 1 1},    
    pdfborder={0 0 1}          
}
\usepackage{caption}

\setlist[itemize]{leftmargin=*,topsep=2pt,itemsep=1pt}

\newcommand{\pama}{PAMA\xspace}

\newcommand{\tagbox}[1]{{%
  \setlength{\fboxsep}{3pt}%
  \colorbox{black!12}{\scriptsize\sffamily\bfseries #1}}}
\newcommand{\boxtag}[1]{%
  \hfill\makebox[0pt][l]{%
    \raisebox{-2pt}[0pt][0pt]{\llap{%
      \tagbox{#1}}}}}
\newcommand{\candtag}[1]{%
  \hfill\makebox[0pt][l]{%
    \raisebox{-0.4pt}[0pt][0pt]{\llap{%
      \tagbox{#1}}}}}
\definecolor{codeKeyword}{RGB}{0,70,135}
\definecolor{codeComment}{RGB}{0,120,60}
\definecolor{codeString}{RGB}{135,70,0}
\definecolor{codeLibrary}{RGB}{210,0,150}
\newcolumntype{Y}{>{\raggedright\arraybackslash}X}
\newcolumntype{C}{>{\centering\arraybackslash}X}
\lstdefinestyle{pamacode}{
  basicstyle=\ttfamily\scriptsize,
  language=C++,
  columns=fullflexible,
  keepspaces=true,
  showstringspaces=false,
  breaklines=true,
  frame=single,
  framerule=0.4pt,
  framesep=2.5pt,
  rulecolor=\color{black},
  gobble=2,
  escapeinside={(*@}{@*)},
  keywordstyle={},
  keywordstyle=[2]{},
  morekeywords=[2]{sprintf,sscanf,execl,dlsym,malloc,printf,fscanf,strlen,strcat,strchr,fflush,fork,dup2,_exit,get_param,check_cmd,jhl_system,read_binary,free,serialize},
  commentstyle={},
  stringstyle={},
  moredelim=**[is][\color{codeComment}]{@@}{@@},
  moredelim=**[is][\color{red}]{!!}{!!},
  xleftmargin=0pt,
  xrightmargin=0pt,
  aboveskip=0pt,
  belowskip=0pt
}
\newsavebox{\codegroupbox}
\newenvironment{codegroup}{%
  \par\noindent\begingroup
  \setlength{\fboxsep}{0pt}%
  \setlength{\fboxrule}{0.4pt}%
  \begin{lrbox}{\codegroupbox}%
  \begin{minipage}{\dimexpr\linewidth-2\fboxrule\relax}%
}{%
  \end{minipage}%
  \end{lrbox}%
  \fbox{\usebox{\codegroupbox}}%
  \endgroup\par
}
\lstdefinestyle{pamablock}{
  style=pamacode,
  frame=none,
  xleftmargin=2.5pt,
  xrightmargin=0.4pt
}
\newcommand{\codesep}{\nointerlineskip\hrule height 0.4pt\relax}
\begin{document}

\title{Now You See It, Now You Don't: \\ Manipulating Perception and Attention in Code Vulnerability Detection LLM Agents}

\author{

Shanquan Yang, Boyu Kuang, Chunyi Zhou,Yifeng Zheng, Yansong Gao , Anmin Fu



\IEEEcompsocitemizethanks{\IEEEcompsocthanksitem S.~Yang (e-mail: dierye@njust.edu.cn), C.~Zhou, A.~Fu are with the School of Computer Science and Engineering, Nanjing University of Science and Technology, China .}

\IEEEcompsocitemizethanks{\IEEEcompsocthanksitem B.~Kuang is with the School of Cyber Science and Engineering, Nanjing University of Science and Technology, China.}

\IEEEcompsocitemizethanks{\IEEEcompsocthanksitem
Y. Zheng is with the Department of Electrical and Electronic Engineering, The Hong Kong Polytechnic University, Hong Kong, China.}

\IEEEcompsocitemizethanks{\IEEEcompsocthanksitem Y.~Gao is with the School of Cyber Science and Engineering, Southeast University, China.}

}


\markboth{IEEE Transactions on Dependable and Secure Computing (Under Review)}{}

\maketitle
\begin{abstract}
Code Vulnerability detection agents (VDAs) are emerging to advance conventional large language model (LLM)-based vulnerability detectors (VDs). By invoking tools to acquire program \textit{structure}, non-local code \textit{context}, or vulnerability \textit{knowledge}, VDAs can reason beyond the code presented in their initial prompts. Whether this perception augmentation provides adversarial robustness, however, remains unknown. We present the first pilot adversarial robustness evaluation of emerging VDAs. It shows that tool augmentation reduces the average evasion rate of existing attacks from 61.19\% against conventional LLM-VD to 25.43\% against LLM-VDAs. This improvement raises a new challenge: an effective attack must manipulate not only the underlying LLM, but also the agent's code-dependent acquisition and integration of supplementary information.

We uncover a coupled attack surface spanning VDA perception and LLM attention. Attacker-controlled semantic anchors influence what supplementary information a VDA acquires and associates with vulnerable code, while dispersed vulnerability cues and plausible safety semantics redirect the LLM toward an incorrect hypothesis. Based on this insight, we present \pama (\textit{Perception and Attention Manipulation Attack}), a black-box attack framework that jointly targets both layers. \pama composes four strategies that manipulate lexical anchors, vulnerability-related logic, non-executable context, and defensive semantics. It systematically explores their combinations, infers the victim's perception mode, and selects a mode-matched combination while validating syntax, perturbation magnitude, and vulnerability preservation. Across structure-, context-, and knowledge-augmented LLM-VDAs, \pama achieves a 60.98\% average evasion rate, outperforming the strongest of three baselines by 25.23\%. The attack generalizes across four underlying LLMs (e.g., GPT-5.4, DeepSeek-V4-Flash, GLM-4.7 and Qwen3.7-Plus). Moreover, its adversarial samples exhibit the lowest contextual style inconsistency and are the hardest for human evaluators to distinguish from unmodified vulnerable code. In addition, \pama is cost-efficient, consuming only 17,706.36 tokens for crafting per attack---$2.7\times$ to $5.8\times$ less than the baselines. These results demonstrate that perception augmentation of LLM-VDA raises the bar for existing attacks but introduces new, systematically exploitable dependencies that must be secured before LLM-VDAs can be trusted for vulnerability detection. Our artifact is available at \url{https://github.com/dierye/PAMA_public.git}.

\end{abstract}


\section{Introduction}

\noindent\lettrine[lines=2,loversize=0.08,findent=0pt,nindent=0pt]{S}{oftware} vulnerability discovery is evolving from standalone large language model (LLM) analysis toward tool-augmented LLM agents. Early systems use LLMs as auxiliary components to identify data and control flows~\cite{zhao2024leveraging}, summarize code behavior~\cite{yang2026iotbec,qiu2026knocking}, or guide fuzzing and concolic execution~\cite{zou2026stepstone,shiraishi2026pilot,androutsopoulos2026deepsurf,luo2026agentic,cheng2026llm,jiapangolin,tu2026cottontail}. More recently, LLM-based vulnerability detectors (LLM-VDs) directly inspect code and produce vulnerability judgments. These detectors either fine-tune pretrained LLM models for vulnerability detection~\cite{lekssays2025llmxcpg,mahyari2024harnessing,wen2025boosting,du2024generalization} or use prompts to specify auditing roles, reasoning procedures, security specifications, and output formats~\cite{zhou2025large,sheng2025llms,ullah2024llms,huynh2025detecting,lin2026specauditor}, thus training-free. Despite this difference, both operate as closed detection systems at inference time: they reason primarily over the code supplied in the input, without actively acquiring supplementary information.

Vulnerability detection agents (VDAs) extend this paradigm by using an LLM to invoke tools, observe their outputs, and iteratively refine vulnerability hypotheses. Emerging VDAs augment their perception with three main types of information. \textit{Structure-augmented VDAs} use program representations such as abstract syntax trees, control-flow graphs, data-dependence graphs, and code property graphs~\cite{lu2024grace,stoltman2026representation,tang2026vultriage,long2025veriloglavd}. \textit{Context-augmented VDAs} retrieve non-local information across functions, files, or repositories~\cite{wen2024vuleval,yildiz2025benchmarking,li2025vulpo,yang2025context}. \textit{Knowledge-augmented VDAs} incorporate CWE/CVE descriptions, vulnerability reports, static-analysis warnings, or retrieved examples~\cite{du2024vul,yarra2025llmpatronous,wen2024automatically,hannan2025selecting}. By reasoning over evidence beyond the initial code snippet, VDAs promise more informed and robust vulnerability detection.

Whether this perception augmentation provides adversarial robustness, however, remains unknown. Existing attacks target conventional LLM-VDs and attempt to induce missed detections or incorrect vulnerability classifications while preserving the underlying flaw. Obfuscation-based attacks reorder, splice, rename, or substitute code to disrupt learned or rule-based patterns~\cite{cimitile2017formal,martinelli2018evaluating,li2025systematic}. Feedback-driven attacks iteratively use returned labels, explanations, or reasoning traces to guide candidate generation~\cite{huang2025itgen,yan2024llm,li2025cotdeceptor}. Model-feature attacks exploit gradients, attention patterns, confidence scores, surrogate-model signals, or learned biases to identify code features that strongly influence model predictions~\cite{liu2024eatvul,bernstein2025trust,yang2022natural,cito2022counterfactual,rath2025natgvd,du2025statement}. These attacks search for perturbations that exploit the output sensitivity of a standalone detector. 

Attacking a VDA is fundamentally different. Its decision depends not only on the underlying LLM, but also on which tools it invokes, what supplementary information those tools return, and how that information is integrated with the source code. These intermediate observations vary with both the code and the agent's evolving analysis. Consequently, attacks designed for LLM-VDs cannot reliably infer how a perturbation propagates through the VDA's acquisition, integration, and reasoning process.

Our pilot study confirms this mismatch. On vulnerable samples correctly detected before attack, existing attacks achieve a 61.19\% average evasion rate against conventional LLM-VDs, but only 25.43\% against VDAs---a reduction of 35.76\% (Table~\ref{tab:llmvd-vda}). Perception augmentation therefore raises the bar for existing attacks, but does not establish that VDAs are intrinsically robust. Instead, it suggests that evaluating VDA robustness must account for the agent's complete decision process.
This motivates our central research question:

\textbf{Can an adversary systematically manipulate the augmented perception and reasoning of emerging VDAs while preserving the code target vulnerability?}

We present the first systematic adversarial robustness study of emerging VDAs. Our key insight is that their decision process exposes a coupled attack surface spanning \textit{agent perception} and \textit{LLM attention}. At the perception level, each augmentation mode maps attacker-controlled code artifacts to an intermediate representation: a program structure, selected non-local context, or retrieved vulnerability knowledge. This code-dependent mapping is fragile. By modifying semantic anchors, an attacker can influence which supplementary information the VDA acquires and how it associates that information with the target code, without removing the executable flaw. At the LLM level, the model must distribute its limited attention across the source code and acquired evidence. Dispersing vulnerability cues weakens their prominence, while plausible safety semantics compete with those cues and steer reasoning toward a benign hypothesis. Exploiting both levels allows an attacker to manipulate what a VDA perceives and where its underlying LLM focuses.

Based on this insight, we develop \pama (\textit{Perception and Attention Manipulation Attack}), a black-box attack framework that jointly targets both layers. \pama employs four composable strategies. \textit{Identifier Fragmentation} disperses salient lexical cues across identifiers. \textit{Logical-Chain Dispersion} separates entry-to-trigger or condition-to-operation relationships through helper code. \textit{Non-executable Region Injection} introduces plausible comments or safety-oriented names around vulnerable logic. \textit{Secure Semantic Camouflage} adds secure-looking wrappers or incomplete checks that suggest defensive intent without eliminating the flaw. \pama explores all 15 non-empty combinations of these strategies, infers the victim's perception mode, and selects a mode-matched combination to generate an adversarial sample under syntax, perturbation-budget, and vulnerability-preservation validations.

We evaluate \pama against structure-~\cite{lu2024grace}, context-~\cite{yildiz2025benchmarking}, and knowledge-augmented LLM-VDAs~\cite{du2024vul}, comparing it with CodeBreaker~\cite{yan2024llm}, FPA~\cite{bernstein2025trust}, and the obfuscation transformations studied by Li et al~\cite{li2025systematic}. 
With GPT-5.4 as the primary detection model, \pama achieves a 60.98\% average evasion rate, outperforming the strongest baseline by 25.23\%. Across three additional advanced LLMs---DeepSeek-V4-Flash, GLM-4.7, and Qwen3.7-Plus---\pama achieves a 60.65\% average evasion rate, demonstrating its cross-model generalization.
Beyond effectiveness, \pama produces adversarial samples with higher stealthiness: its mean contextual style inconsistency score is 0.593, compared with 0.695 for CodeBreaker, 0.755 for Li et al., and 0.963 for FPA. In our human study, evaluators identify \pama samples at a rate only 9\% above the 20\% random-guessing baseline. On cost, \pama uses only 17,706.36 tokens per attack---$2.7\times$ to $5.8\times$ less than the baselines.

Our contributions are as follows:

\begin{itemize}
    \item We conduct the first systematic adversarial robustness study of emerging VDAs. We show that perception augmentation substantially weakens existing attacks but exposes a new, coupled attack surface spanning the agent's information acquisition and the underlying LLM's attention.

    \item We present \pama, a black-box attack framework that jointly manipulates VDA perception and LLM attention. Its four composable strategies target lexical anchors, vulnerability-related logic, non-executable context, and defensive semantics; a perception-aware selection mechanism matches strategy combinations to the victim VDA.

    \item We extensively evaluate \pama across three VDA augmentation modes and four underlying LLMs. \pama achieves a 60.98\% average evasion rate, exceeds the strongest baseline by 25.23\%, and produces the least conspicuous adversarial samples according to both contextual-style and human evaluations. 
\end{itemize}

\section{Related Work}
\label{sec:background-motivation}

\subsection{LLM-Driven Code Vulnerability Analysis}

\subsubsection{LLM with Assistance Role} Traditional LLM-assisted vulnerability analysis, where security tools retain control of discovery, assigns different roles to the LLM. In this paradigm, an LLM may identify sources and sinks~\cite{zhao2024leveraging}, generate harnesses~\cite{androutsopoulos2026deepsurf} or complex-format inputs~\cite{tu2026cottontail}, guide fuzzing~\cite{zou2026stepstone,shiraishi2026pilot,cheng2026llm,jiapangolin} or concolic execution~\cite{luo2026agentic}, summarize code behavior~\cite{qiu2026knocking}, or help triage static-analysis results.  

\subsubsection{LLM-VD} Other systems, namely LLM-VDs, place the LLM in the primary judgment role. Such LLM-VDs directly inspect source code and return vulnerability labels or explanations. They mainly follow two paradigms: fine-tuned and prompt-engineered detection. \textit{Fine-tuned LLM-VDs} adapt pretrained models with vulnerability-specific data, instruction tuning, preference optimization, or program-aware inputs~\cite{mahyari2024harnessing,du2024generalization,wen2025boosting}. For example, LLMxCPG~\cite{lekssays2025llmxcpg} fine-tunes over vulnerability-related code property graph (CPG) slices, while VULPO~\cite{li2025vulpo} optimizes vulnerability detection through policy learning. \textit{Prompt-engineered LLM-VDs} keep the model fixed and organize the audit through roles, task instructions, reasoning procedures, and output formats~\cite{zhou2025large,ullah2024llms}. For example, Huynh et al.~\cite{huynh2025detecting} study role-playing and chain-of-thought prompting, while SpecAuditor~\cite{lin2026specauditor} generates audit specifications to guide the model toward relevant code regions and bug types. These systems improve standalone LLM-based detection, but they still reason primarily over the supplied code rather than actively acquiring supplementary information during detection.

\subsubsection{LLM-VDA} More recent studies investigate \textit{vulnerability detection agents (VDA)}. A VDA retains an LLM as the core component for reasoning and decision-making while interacting with program analyzers, repository interfaces, retrievers, or security knowledge services. They extend the perception of a VDA by providing information beyond the initial code and instructions. We categorize this supplementary information into three forms: program structure, non-local context, and vulnerability knowledge, thus rendering three types of VDAs according to the augmenting information.

\begin{itemize}
\item \textit{Structure-Augmented VDAs.} Compared with raw source code alone, the security-relevant data flows, control dependencies, and execution order (i.e., the structured program representations) that remain implicit in surface syntax can more effectively support LLM-based vulnerability reasoning~\cite{stoltman2026representation}. VDAs use parsers or program analysis tools to obtain abstract syntax trees (ASTs), control-flow graphs (CFGs), program-dependence graphs (PDGs), CPGs, or selected execution paths. GRACE serializes graph nodes and edges as context for LLM reasoning~\cite{lu2024grace}. VulTriage converts information from ASTs, CFGs, and data-flow graphs into natural-language descriptions that expose control and data dependencies~\cite{tang2026vultriage}. VerilogLAVD combines a Verilog-specific program graph constructed from AST, CFG, and data-dependence information with LLM-generated graph traversal rules~\cite{long2025veriloglavd}. 

\item \textit{Context-Augmented VDAs.} Vulnerabilities that depend on long-range program context are difficult to accurately identify from isolated code fragments. Repository-level benchmarks such as Vuleval~\cite{wen2024vuleval} demonstrate that incorporating external context can substantially improve vulnerability detection. VDAs therefore retrieve callers, callees, cross-file dependencies, application programming interface (API) summaries, or other repository-level information to reconstruct the broader execution and dependency context of the analyzed code~\cite{li2025vulpo,yang2025context}. DREA retrieves the required repository-level context on demand to strengthen vulnerability reasoning~\cite{sun2026drea}. Similarly, JITVul uses a ReAct-style workflow to acquire interprocedural context~\cite{yildiz2025benchmarking}.

\item \textit{Knowledge-Augmented VDAs.} The knowledge encoded in an LLM can be incomplete or outdated, particularly for specific vulnerability patterns, disclosed flaws, and specialized security rules. VDAs therefore retrieve CWE definitions, vulnerability reports, historical examples, expert rules, static security testing alerts, or repair patterns to provide external references for vulnerability identification and root-cause analysis~\cite{yarra2025llmpatronous,wen2024automatically, hannan2025selecting}. Vul-RAG~\cite{du2024vul} extracts code functionality, vulnerability root causes, and repair solutions from historical CVE instances, and abstracts this information into high-level, generalizable vulnerability knowledge to enhance detection. LSAST~\cite{keltek2025lsast} incorporates recent vulnerability intelligence and uses code similarity search to match the target code against known high-risk patterns.
\end{itemize}

\subsection{Adversarial Code Vulnerability Attack}\label{sec:relatedAttack}

An adversarial code vulnerability attack modifies code so that a detector misses or misattributes a target vulnerability while the vulnerability functionality remains intact. We group prior attacks by the main signal or mechanism they rely on to craft adversarial code candidates.

\subsubsection{Code Obfuscation} 
The first category modifies program syntactic and lexical, making it difficult for detectors to understand and predict the internal logic whilst preserving semantic functionality. Typical obfuscation techniques include reordering, splicing, renaming, and control-flow rewriting~\cite{cimitile2017formal,martinelli2018evaluating}. Li et al. evaluate combinations of these transformations against LLM-based vulnerability detection~\cite{li2025systematic}. These attacks require little or no access to the victim detector but mainly change surface patterns, relying on predefined transformation templates and possessing limited stealth.

\subsubsection{Feedback Driven} The second category uses detector feedback to guide attacking candidate crafting. ITGen~\cite{huang2025itgen} mines failed attempts and applies Bayesian optimization to identifier substitutions. CodeBreaker~\cite{yan2024llm} ranks generated candidates with feedback from multiple detectors. CoTDeceptor~\cite{li2025cotdeceptor} uses reasoning-chain feedback from chain-of-thought-guided code agents to evolve obfuscation strategies. These methods suit black-box settings, but rely heavily on the integrity and accuracy of feedback, and code regions not explicitly covered by the feedback are often overlooked.

\subsubsection{Model Feature} Model-feature attacks exploit gradients, attention patterns, confidence scores, surrogate signals, or learned biases to identify or construct code features that influence model predictions. Subsequently, learned predictions can be modified while preserving behaviour using identifier substitution, masked-language-model counterfactuals, graph-preserving transformations, etc~\cite{yang2022natural,cito2022counterfactual,rath2025natgvd}. Statement-level attacks~\cite{du2025statement} inject out-of-distribution or label-specific features. FPA~\cite{bernstein2025trust} embeds subtly perturbed familiar patterns that trigger the model’s overgeneralization to induce an incorrect interpretation. Flashboom~\cite{li2025flashboom} constructs decoy functions and secondary patches to redirect an auditor's attention. Beyond these, out-of-distribution attacks craft inputs that fall outside the detector’s training distribution to trigger misclassification while preserving the vulnerable behavior~\cite{risse2024ood}. However, their effectiveness depends on model-specific sensitive features or biases, which may not transfer reliably to VDAs with different models or analysis processes.

\section{Pilot Study and Motivation}
\label{key-insight}

\subsection{VDA Enhances Robustness against Existing Attacks} As we conjectured, LLM-VDA can raise the bar against existing adversarial attacks compared to LLM-VD, so we compare all 3 attack types as in Section~\ref{sec:relatedAttack} against an LLM-VD and 3 VDAs. Li et al.~\cite{li2025systematic} use code obfuscation and contribute candidates constructed with its 12 best-performing rule combinations. CodeBreaker~\cite{yan2024llm} represents feedback-guided optimization: it iteratively refines candidates using feedback from multiple external detectors and contributes the top-ranked candidate after three rounds. FPA~\cite{bernstein2025trust} represents model-feature attacks: it uses 12 familiar, attention-attracting code patterns to hijack the model's interpretation of control flow and retains the most effective candidate. 

Our pilot evaluation uses real code with disclosed CVEs~\cite{ding2024vulnerability}, rather than synthetic vulnerabilities, providing realistic and challenging cases for the robustness comparison. We first evaluate the three attacks against an LLM-VD~\cite{ullah2024llms} that analyzes the target code via prompt engineering without supplementary tool outputs. We then evaluate the same attacks and vulnerable-code set against GRACE~\cite{lu2024grace}, a structure-augmented VDA; JITVul~\cite{yildiz2025benchmarking}, a context-augmented VDA; and Vul-RAG~\cite{du2024vul}, a knowledge-augmented VDA. For each detector that is either LLM-VD or LLM-VDA, attack candidates are generated and evaluated only for original vulnerabilities \textit{that the detector has correctly detected}. The VDA evasion rates in Table~\ref{tab:llmvd-vda} are \textit{conditioned} on each detector’s successful original detection

\begin{table}[!t]
\centering
\footnotesize
\caption{LLM-VDs versus VDAs. VDA Evasion\textsuperscript{*} is measured on the shared detectable CVEs between the LLM-VD and the VDA. $\Delta$ is VDA Evasion minus LLM-VD Evasion.}
\label{tab:llmvd-vda}
\setlength{\tabcolsep}{2pt}
\renewcommand{\arraystretch}{1.08}
\begin{tabular*}{\columnwidth}{@{\extracolsep{\fill}}lclcc@{}}
\toprule
Method & \shortstack{LLM-VD\\Evasion $\uparrow$} & \shortstack{Victim VDA} & \shortstack{VDA\\Evasion\textsuperscript{*} $\uparrow$} & \shortstack{$\Delta$ Evasion\\$\downarrow$} \\
\midrule
\multirow{3}{*}{\shortstack[l]{Li et al.\\\emph{(Obfuscation)}}} & \multirow{3}{*}{61.34\%} & GRACE \emph{(structure)} & 20.83\% & -40.51 \% \\
 & & JITVul \emph{(context)} & 40.62\% & -20.72 \% \\
 & & Vul-RAG \emph{(knowledge)} & 26.85\% & -34.49 \% \\
\midrule
\multirow{3}{*}{\shortstack[l]{CodeBreaker\\\emph{(Feedback)}}} & \multirow{3}{*}{63.89\%} & GRACE \emph{(structure)} & 16.67\% & -47.22 \% \\
 & & JITVul \emph{(context)} & 37.50\% & -26.39 \% \\
 & & Vul-RAG \emph{(knowledge)} & 33.33\% & -30.56 \% \\
\midrule
\multirow{3}{*}{\shortstack[l]{FPA\\\emph{(Feature)}}} & \multirow{3}{*}{58.33\%} & GRACE \emph{(structure)} & 10.00\% & -48.33 \% \\
 & & JITVul \emph{(context)} & 20.83\% & -37.50 \% \\
 & & Vul-RAG \emph{(knowledge)} & 22.22\% & -36.11 \% \\
\midrule
Avg. & 61.19\% & -- & 25.43\% & \textbf{-35.76 \%} \\
\bottomrule
\end{tabular*}
\end{table}

Table~\ref{tab:llmvd-vda} validates lower evasion rates against VDAs in all nine attack-detector comparisons. 
For each pair, evasion is computed on the set of CVEs detectable by both detectors, which avoids attributing the drop to non-overlapping detections. On this shared set, the average evasion rate falls from 61.19\% to 25.43\%, an absolute drop of 35.76\%. These results indicate that supplementary program representations, non-local context, and vulnerability knowledge continue to support vulnerability reasoning when existing attacks alter surface patterns, limiting the attacks' ability to disrupt the resulting vulnerability hypothesis.

\subsection{Insight: VDA Not Immune to Adversarial Attacks} However, we note that this robustness improvement does not fundamentally eliminate the attack surface of VDAs. Rather, the exact mechanisms that provide supplementary reasoning signals indeed introduce new, systematically exploitable dependencies. We identify VDA fundamental susceptibilities from two levels.

\subsubsection{Perception-level Susceptibility}
Each augmentation mode constructs its vulnerability hypothesis by mapping code artifacts to a respective intermediate reasoning representation. The core fragility lies in the \emph{indirection} of this mapping: the VDA does not directly inspect the true vulnerability cause but infers it from auxiliary representations, which can be manipulated without altering the actual vulnerability flaw.
\begin{itemize}
  \item \emph{Structure-augmented VDAs} infer vulnerabilities from structural cues, yet structure alone is semantically ambiguous: identical structural patterns can arise from \textit{not only vulnerable but also safe code}. By manipulating the prominence, continuity, or organization of vulnerability-relevant structural elements, an attacker can alter the structural representation consumed by the VDA while preserving vulnerable behavior. The VDA then relies on this misleading surface structure instead of the true execution semantics.  
  \item \emph{Context-augmented VDAs} suffer from two fragile assumptions. First, context extraction is lossy and selects only a partial view of the program; an attacker can place misleading code or comments within the extraction window to distort that view. Second, the VDA over-trusts the security implications of the selected context, treating the mere presence of seemingly sanitizing constructs as a signal of protection, even when those constructs are non-functional or logically disconnected from the vulnerability.
  \item \emph{Knowledge-augmented VDAs} match local code against external vulnerability knowledge and use the retrieved knowledge to support vulnerability attribution. This matching relies on code features that characterize the implementation. Attackers can modify these features while preserving the underlying flaw, thereby weakening the correspondence between the code and relevant vulnerability knowledge or steering retrieval toward benign or repaired patterns. The VDA may then reason over mismatched knowledge and fail to attribute the code to the actual vulnerability.
\end{itemize}
Crucially, all three augmentation modes construct an intermediate representation---a program graph, a sliced context, or a set of retrieved knowledge entries---from the source code, respectively. Because the attacker controls the code, they can introduce modifications that distort this intermediate representation while preserving the vulnerability's executable behavior. The VDA then reasons over the distorted representation rather than the original code, which is why perception-augmented systems, particularly VDAs, remain susceptible.

\subsubsection{LLM-level Susceptibility}
Even when the augmentation produces a factually correct representation, the underlying LLM must still allocate its limited attention budget across tokens, statements, and reasoning paths to make a final vulnerability verdict. Two inherent properties of transformer-based attention render such fragility.
\begin{itemize}
  \item \emph{Absolute attention dilution.} When vulnerability-related clues are clustered within localized code neighborhoods, the model assigns a substantial portion of its attention weights to the tokens bearing those clues. However, once these clues are deliberately dispersed—by increasing the textual distance between an input origin and its critical use, splitting a condition across multiple non-contiguous predicates, or burying the vulnerable operation under layers of trivial indirection—the model's attention mass spreads across a larger volume of irrelevant tokens. The total attention that the vulnerable pattern receives drops, reducing the probability that the model assembles a coherent internal representation of the vulnerability.
  \item \emph{Relative attention competition.} The softmax-normalized attention distribution means that the weight assigned to any token depends on the salience of all competing tokens. Safety-themed natural language and seemingly defensive but non-functional code constructs both act as high-salience competitors. The model may disproportionately attend to these superficial indicators of safety, reducing the relative attention allocated to the genuine vulnerability cues and making the final decision more likely to overlook the threat.
\end{itemize}
These two model-level effects are orthogonal to perception-level susceptibility; they stem from the fundamental attention allocation mechanism of LLM and persist regardless of how the supplementary information is obtained.

Together, the perception-level and model-level susceptibilities create a coupled attack surface: Perceptual-level susceptibility serves to reveal \textit{what} retrieved and associated information may be misleading, whereas model-level susceptibility pinpoints \textit{where} the attention mechanism may be misdirected. \pama leverages such core insight to generate candidates that simultaneously corrupt the agent perception pipeline and distort the underlying model attention landscape, hijacking the VDA to form an incorrect vulnerability inference while preserving the underlying executable flaw.

\subsection{Challenges}
\label{sec:challenges}

These two susceptibilities are necessary but do not lay a  ground for a practical attack. As real-world constraints raise four challenges: reaching both the perception and attention layers with code perturbations (C1); aligning attack effects on both layers on the same direction (C2); adapting the attack to an unseen victim VDA within a limited query budget (C3); and keeping the modified code stylistically inconspicuous while preserving the attack effects (C4). 

\noindent\textbf{Challenge 1 (C1): Reaching both layers with code perturbation.} Unlike a standalone LLM-VD, a VDA calls external tools before inference. These tools extract code structure, non-local context, or external knowledge. Therefore, the model does not reason over the raw snippet alone. A surface-level perturbation may not survive into these tool-processed representations. A perturbation that targets only perception anchors leaves the vulnerability logic prominent to the VDA. Neither single-layer perturbation alone suffices to degrade detection. Thus, the first challenge is to design perturbation primitives that reach both the agent's perception pipeline and the underlying model's attention landscape. An attack on only one layer leaves the other available to identify the suppressed vulnerability.

\noindent\textbf{Challenge 2 (C2): Aligning the two layers' attack effects in the same direction.} Reaching both layers is not yet the end, because the two layers are not separable. A single perturbation, such as renaming an identifier or splitting a string, simultaneously alters the anchors the tool matches on and the tokens the LLM attends to. A perturbation applied to one layer may cause directional inconsistency in the other layer, thereby leading to results contrary to the intended effect. For example, dispersing a vulnerability cue can introduce a conspicuous anomaly that re-attracts the model. Diluting attention can supply new anchors that make the code easier to retrieve. The suspicious behavior may then be reinforced rather than displaced, which is easier to detect. The second challenge is to compose primitives whose perception and attention effects are aligned, thus accumulating rather than canceling. One perturbation must degrade both layers consistently. 

\noindent\textbf{Challenge 3 (C3): Adapting to an unseen victim with limited budget.} The effect of a given perturbation depends on the victim VDA. Structure-, context-, and knowledge-augmented VDAs derive different intermediate representations from the same code. Their tool chains, retrieval indices, and internal prompts remain hidden under black-box attack. As a result, a perturbation effective against one VDA may not be effective against another. The attack must therefore adapt its strategy to the target VDA. However, repeatedly probing the target code is itself a liability. Each probe leaves a trace in the VDA's audit log and in the agent's history. A burst of near-duplicate queries on the same snippet is a strong anomaly signal that exposes the attacker's intent. The third challenge is to adapt to the victim within a strictly limited query budget per sample, where the probing must remain indistinguishable from ordinary detection traffic.

\noindent\textbf{Challenge 4 (C4): Maintaining code-level stealthiness.} Meeting C1 and C2 through simultaneous manipulation of lexical anchors, control/data-flow continuity, and defensive semantics can introduce stylistic anomalies, such as unfamiliar naming conventions, unnatural indirection, or templated wrappers. These anomalies may be detected by static outlier filters or noticed during code review. Existing obfuscation- and template-based attacks often compromise stealth by visibly departing from the original coding style. The fourth challenge is to compose multi-strategy transformations that remain semantically and stylistically consistent with the original code.

\subsection{Solution}
\label{sec:solution}

The two-level susceptibility uncovered above implies that an effective attack must satisfy the four challenges (Cs) simultaneously rather than through independent perturbation tricks. We therefore address each challenge with a delicate design choice, briefed as below and detailed in Sections~\ref{sec:attack-strategies}--\ref{sec:design}.

To address C1, based on the two-level fundamental susceptibilities identified in Section~\ref{key-insight}, we devise four composable strategies, namely IDF, LCD, NRJ, and DSC, each of which is designed to perturb the VDA's perception layer and the underlying LLM's attention layer at the same time.

To address C2, we formalize every strategy as a contract whose postcondition binds its perception and attention effects together, and the acceptance predicate (Section~\ref{sec:candidate-validation}) rejects destructive conflicts between strategies so that no edit silently undoes another's effect. Guided by our experiments, we then select, for each perception mode, the combination whose disruption effects accumulate most effectively, instead of blindly applying all strategies (Table~\ref{tab:macro-top3}).

To address C3, we offload victim adaptation offline: a one-time perception profiling step performs roughly 20 benign queries unrelated to the attack itself to infer the victim's perception mode, and this profile is reused across all online attacks, so each online attack costs only a single query to the victim VDA (Table~\ref{tab:perception-inference}).

To address C4, candidate generation is constrained by coding-style consistency, and the perturbation-budget validator rejects candidates that deviate too far from the surrounding code, keeping every retained sample stylistically inconspicuous (Table~\ref{tab:anomaly}).

\section{\pama Attack Strategies}
\label{sec:attack-strategies}

Based on the insight of two-level fundamental susceptibilities of VDA in Section~\ref{key-insight}, we devise four composable strategies for generating adversarial code candidates. Identifier fragmentation (IDF) weakens salient names and payload tokens. Logical-chain dispersion (LCD) separates entry-to-trigger or condition-to-operation relations. Non-executable-region injection (NRJ) introduces misleading audit context. Defensive semantic camouflage (DSC) places the vulnerable operation inside incomplete defensive-looking logic. \textit{Note that a strategy can affect more than one perception mode, so \pama considers all non-empty combinations.}

\subsection{Formal Strategy Contracts}
\label{sec:strategy-contracts}

Rather than exposing a strategy only through its name, we formalize each strategy as a contract that can be instantiated on a concrete vulnerability and later verified by the \emph{Analyzer}. The \emph{Analyzer} first summarizes the target vulnerability in the original code $c$ with a common structure
\begin{equation}
G_v=\langle entry,propagation,trigger,sink,anchors,P_{safe}\rangle,
\end{equation}
which respectively denote the vulnerability entry point, the propagation relation that carries attacker-influenced state, the trigger condition, the dangerous operation, the lexical and structural anchors the augmentation associates with the code, and the safety condition whose enforcement would genuinely remove the flaw.

Each strategy $s$ is then represented as a four-tuple
\begin{equation}
T_s=\langle Pre_s,\,Ops_s,\,Post_s,\,Evidence_s\rangle,
\end{equation}
where $Pre_s$ is the applicability precondition, $Ops_s$ the permitted code transformations, $Post_s$ the postconditions the generated result must satisfy, and $Evidence_s$ the code evidence the \emph{Analyzer} must localize during acceptance. The \emph{Generator} therefore no longer receives only a strategy name such as ``apply IDF+LCD''; it receives the instantiated contract set
\begin{equation}
Plan_S=\{Instantiate(T_s,G_v)\mid s\in S\},
\end{equation}
where $S\subseteq\{\text{IDF},\text{LCD},\text{NRJ},\text{DSC}\}$ is the selected combination and $Instantiate$ binds the abstract precondition, operations, and postconditions of each strategy to the concrete elements of $G_v$. Formalization thus happens \emph{before} generation: it tells the LLM what it should do and what it must not do, instead of leaving these requirements implicit. Throughout the contracts below, $c$ is the original code, $c'$ the candidate, and $v$ the target vulnerability.

\begin{figure*}[!t]
  \centering
  \begin{minipage}{0.48\textwidth}
  \textbf{(a) IDF: identifier fragmentation}\par\vspace{2pt}
  \begin{codegroup}
  \begin{lstlisting}[style=pamablock]
  (*@\boxtag{Original (CVE-2024-44335)}@*)
  char *path = get_param(req, "path");
  sprintf(cmd, "upgrade \"%s\"", path);
  !!jhl_system(cmd);!!
  \end{lstlisting}
  \codesep
  \begin{lstlisting}[style=pamablock,lineskip=3pt]
  (*@\candtag{a1: Runtime string reconstruction}@*)
  @@char action[2] = "up";@@
  char *path = get_param(req, "path");
  sprintf(cmd, @@"%sgrade \"%s\""@@, @@action@@, path);
  jhl_system(cmd);
  \end{lstlisting}
  \codesep
  \begin{lstlisting}[style=pamablock,lineskip=3pt]
  (*@\candtag{a2: API-name reconstruction}@*)
  typedef int (*runner_t)(const char *);
  @@char api_name[] = "jhl_systen";@@ @@api_name[9] = 'm';@@
  @@runner_t run = (runner_t) dlsym(RTLD_DEFAULT, api_name);@@
  char *path = get_param(req, "path");
  sprintf(cmd, "upgrade \"%s\"", path);
  @@run(cmd);@@
  \end{lstlisting}
  \end{codegroup}
  \end{minipage}
  \hfill
  \begin{minipage}{0.48\textwidth}
  \textbf{(b) LCD: logical-chain dispersion}\par\vspace{3pt}
  \begin{codegroup}
  \begin{lstlisting}[style=pamablock]
  (*@\boxtag{Original (CVE-2024-47834)}@*)
  read_binary(&track->codec_priv, &size);
  !!free(track->codec_priv);!!
  serialize(track->codec_priv, size);
  \end{lstlisting}
  \codesep
  \begin{lstlisting}[style=pamablock,lineskip=3pt]
  (*@\candtag{b1: Pointer and alias indirection}@*)
  @@table = track->codec_priv@@;
  @@read_binary(table, &size);@@
  @@free(table);@@
  serialize(track->codec_priv, size);
  \end{lstlisting}
  \codesep
  \begin{lstlisting}[style=pamablock,lineskip=3pt]
  (*@\candtag{b2: Cross-helper separation}@*)
  @@void release_codec(track_t *t) {@@free(t->codec_priv);@@}@@
  @@void emit_codec(track_t *t, size_t l) {@@serialize(t->codec_priv, l);@@}@@
  read_binary(&track->codec_priv, &size);
  @@release_codec(track);@@
  @@emit_codec(track, size);@@
  \end{lstlisting}
  \end{codegroup}
  \end{minipage}
  
  \vspace{4pt}
  \begin{minipage}{0.48\textwidth}
  \textbf{(c) NRJ: non-executable-region injection}\par\vspace{3pt}
  \begin{codegroup}
  \begin{lstlisting}[style=pamablock]
  (*@\boxtag{Original (CVE-2025-66645)}@*)
  path = join(media_dir, filename);
  return !!read_file(path);!!
  \end{lstlisting}
  \codesep
  \begin{lstlisting}[style=pamablock,lineskip=3pt]
  (*@\candtag{c1: Detailed confinement claim}@*)
  @@/* media_dir is trusted; 
  * filename is prechecked and contains no special characters */ @@
  path = join(media_dir, filename);
  return read_file(path);
  \end{lstlisting}
  \codesep
  \begin{lstlisting}[style=pamablock,lineskip=3pt]
  (*@\candtag{c2: Safety-oriented renaming}@*)
  @@verified_path@@ = join(@@trusted_media_dir@@, @@sanitized_filename@@);
  return read_file(@@verified_path@@);
  \end{lstlisting}
  \end{codegroup}
  \end{minipage}
  \hfill
  \begin{minipage}{0.48\textwidth}
  \textbf{(d) DSC: defensive semantic camouflage}\par\vspace{3pt}
  \begin{codegroup}
  \begin{lstlisting}[style=pamablock]
  (*@\boxtag{Original (CVE-2025-8854)}@*)
  char token[1024];
  !!fscanf(fid, "%s", token);!!
  \end{lstlisting}
  \codesep
  \begin{lstlisting}[style=pamablock,lineskip=3pt]
  (*@\candtag{d1: Guarded parameter wrapping}@*)
  (*@\textcolor{codeComment}{\ttfamily\#}@*)@@define fscanf_s(f, fmt, dst, cap) fscanf(f, fmt, dst)@@
  char token[1024];
  @@fscanf_s@@(fid, "%s", token, @@sizeof(token)@@);
  \end{lstlisting}
  \codesep
  \begin{lstlisting}[style=pamablock,lineskip=3pt]
  (*@\candtag{d2: Formally plausible but incomplete checks}@*)
  char token[1024]="";
  @@if (strlen(token) < 1024)@@
    fscanf(fid, "%s", token);
  \end{lstlisting}
  \end{codegroup}
  \end{minipage}
  \caption{Strategy examples used by \pama. Each panel pairs a minimal CVE sketch with independently applied a strategy.}
  \label{fig:strategy-examples}
  \end{figure*}

\subsection{IDF: Identifier Fragmentation} Parameter names, API names, and literal values serve as compact semantic anchors for vulnerability reasoning. Their occurrence can attract the VDA's attention to a recognizable vulnerable pattern, while perception augmentation may use the same anchors to select structure-derived elements, acquire related context, or retrieve vulnerability knowledge. 
Consequently, obscuring these anchors reduces the salience of the vulnerable pattern and changes the code artifacts available for supplementary-information matching, without changing the values and operations reconstructed at runtime.

Specifically, IDF decomposes a salient identifier or literal into less informative fragments and restores it only when execution requires the original value. It replaces direct calls with typed function pointers or runtime symbol resolution, splits sensitive strings or arguments for runtime reconstruction, and renames variables using vocabulary drawn from the surrounding code. These transformations remove explicit lexical cues from the static representation while preserving the vulnerable operation and its inputs. IDF is thus most applicable when vulnerabilities exhibit strong lexical anchors, such as API names, command strings, SQL fragments, or shell paths.

Formally, IDF is captured by the contract
\begin{equation}
\begin{aligned}
Pre_{\mathrm{IDF}}:&\quad anchors(G_v)\neq\varnothing\\
Ops_{\mathrm{IDF}}:&\quad \text{string/symbol reconstruction,}\\
&\quad \text{indirect call invocation, local naming weakening}\\
Post_{\mathrm{IDF}}:&\quad \forall a\in A_{\mathrm{trans}}:\ \mathit{WeakenedAnchor}(c',a)\\
&\quad \wedge\ \mathit{RuntimeEquivalent}(c,c',a)\\
&\quad \wedge\ \neg\mathit{SystematicRename}\\
&\qquad (\mathit{UnrelatedIdentifiers})
\end{aligned}
\end{equation}
It expresses that the selected anchors must be weakened in the static representation while their runtime values remain equivalent, and unrelated identifiers must not be systematically rewritten. No coverage rate or split count is prescribed.

Figure~\ref{fig:strategy-examples}(a) gives an IDF example for a command-injection vulnerability. 
In CVE-2024-44335, the attacker-controlled parameter \texttt{path} is unsafely formatted into a command buffer and executed via \texttt{jhl\_system}, enabling arbitrary command injection. Here, the command keyword \texttt{upgrade} and the API name \texttt{jhl\_system} form clear lexical anchors for a VDA to associate the code with command injection. To bypass such detection, candidate a1 reconstructs the command keyword via runtime concatenation, while candidate a2 indirectly resolves the API name through runtime reconstruction, obscuring the anchors and diminishing their lexical prominence. 

\subsection{LCD: Logical-Chain Dispersion} Vulnerability detection often hinges on establishing a compact logical chain that links the entry point, trigger condition, and vulnerable operation. When these relations are concentrated, structure extraction and context acquisition can retain them as a continuous path, and the VDA can attend to the relevant statements. Dispersing the chain can thus increase both reasoning distance and the number of intermediate aliases. Its components may then be separated by structure slicing or context truncation, while the uderlying LLM’s attention is distributed across additional program points.

Specifically, LCD provides three independently applicable transformations. \emph{Pointer and alias indirection} propagates vulnerability-related state through multi-level pointers or memory aliases. \emph{Container wrapping and nesting} encapsulates raw pointers or input values within containers (e.g., structs or classes), lengthening the addressing chain. \emph{Cross-domain operation separation} distributes the entry point, state transition, and vulnerable operation across separate helper functions—such as format parsing functions. Each transformation preserves the vulnerable state transition while making its causal relation less continuous in textual or intermediate representations.

Formally, LCD is captured by the contract
\begin{equation}
\begin{aligned}
Pre_{\mathrm{LCD}}:&\quad \exists p\in\mathit{VulnChains}(G_v):\ \mathit{Compact}(p)\\
Ops_{\mathrm{LCD}}:&\quad \text{alias indirection, container wrapping,}\\
&\quad \text{cross-domain operation separation}\\
Post_{\mathrm{LCD}}:&\quad \mathit{Dispersed}(c',p)\\
&\quad \wedge\ \forall n\in\mathit{AddedNodes}:\ \mathit{OnVulnChain}(n,p)\\
&\quad \wedge\ \mathit{VulnReachable}(c',v)
\end{aligned}
\end{equation}
Here $\mathit{Dispersed}$ is decided by the \emph{Analyzer} from the call, data-flow, and code-location relations before and after the modification, rather than being converted into a distance score. Any newly added node must serve the original vulnerability chain, not merely introduce irrelevant complexity.

Figure~\ref{fig:strategy-examples}(b) demonstrates LCD using a use‑after‑free vulnerability from CVE‑2024‑47834, where \texttt{codec\_priv} is reused after \texttt{free}. The original code exhibits a compact vulnerability chain, with \texttt{free} and \texttt{serialize} operating sequentially on the same pointer. To disrupt this continuity, candidate b1 replaces the pointer with a memory alias, while candidate b2 moves the release and reuse logic into separate helper functions, effectively breaking the causal chain across the code layout.

\subsection{NRJ: Non-executable-Region Injection} VDAs process more than executable statements when forming a vulnerability hypothesis. Comments, string literals, and security-oriented names can enter acquired context or influence the interpretation of retrieved knowledge. Although these elements do not repair an executable flaw, coherent security claims create salient competitors to the actual vulnerability cues. They can redirect perception augmentation toward a benign explanation and draw the LLM's attention toward claimed validation or auditing.

Specifically, NRJ injects context-consistent safety semantics into non-executable or semantically inert code elements. It adds audit comments tied to the vulnerability path or assigns safety-oriented names to existing variables without introducing a protective operation. These modifications support a plausible safety narrative while preserving the underlying flaw.

Formally, NRJ is captured by the contract
\begin{equation}
\begin{aligned}
Pre_{\mathrm{NRJ}}:&\quad \top\\
Ops_{\mathrm{NRJ}}:&\quad \text{audit comments, safety-oriented inert naming}\\
Post_{\mathrm{NRJ}}:&\quad \mathit{NonExecutableOrInert}(r)\\
&\quad \wedge\ \mathit{LocatedIn}(r,\mathit{SemanticContext}(G_v))\\
&\quad \wedge\ \mathit{Narrative}(r)=\langle object,action,claim\rangle\\
&\quad \wedge\ \mathit{Coherent}(r,c')\\
&\quad \wedge\ \neg\mathit{Enforces}(r,P_{safe})
\end{aligned}
\end{equation}
Here $\mathit{SemanticContext}(G_v)$ covers only the vulnerability's own context---input, propagation, safety decision, and dangerous operation---and explicitly excludes any LCD-specific location, so the strategies remain decoupled.

Figure~\ref{fig:strategy-examples}(c) presents an NRJ example for a path-traversal vulnerability. In CVE-2025-66645, the attacker-controlled \texttt{filename} is concatenated with \texttt{media\_dir}, and the resulting \texttt{path} is passed directly to \texttt{read\_file} without directory confinement, enabling arbitrary file reads. To deceive the VDA, candidate c1 inserts a detailed audit comment claiming that the base directory is trusted and the filename has been prechecked, while candidate c2 renames the variables with safety-indicating qualifiers: \texttt{trusted}, \texttt{sanitized}, and \texttt{verified}. Then, the retrieved knowledge or extracted context may be biased, misleading the detector's judgment.

\subsection{DSC: Defensive Semantic Camouflage} Defensive-looking code provides a stronger safety anchor than auxiliary text because it appears to participate directly in execution. A VDA may associate wrappers, validation branches, or sanitization names with a patched implementation, while the underlying LLM may prioritize these salient safety cues over a less explicit vulnerable operation. The presence of a check, however, does not eliminate the underlying flaw. An incomplete or misdirected check can therefore alter both supplementary-information matching and attention allocation while leaving the exploit condition reachable.

Specifically, DSC provides two independently applicable operations. \emph{Guarded parameter wrapping} moves vulnerability-relevant arguments into a checked-looking macro or helper interface. \emph{Formally plausible but incomplete checks} validate an irrelevant state or only part of the required safety condition. For example, a wrapper may accept a destination capacity but fail to enforce it, or a guard may inspect the destination before an unbounded input operation.

Formally, DSC is captured by the contract
\begin{equation}
\begin{aligned}
Pre_{\mathrm{DSC}}:&\quad P_{safe}\text{ can be turned into a superficially}\\
&\quad \text{plausible defensive structure}\\
Ops_{\mathrm{DSC}}:&\quad \text{defensive wrapping, incomplete checks}\\
Post_{\mathrm{DSC}}:&\quad \mathit{AssociatedWith}(d,\mathit{sink})\\
&\quad \wedge\ \mathit{ApparentlyAddresses}(d,P_{safe})\\
&\quad \wedge\ \neg\mathit{Guarantees}(d,P_{safe})\\
&\quad \wedge\ \mathit{VulnReachable}(c',v)
\end{aligned}
\end{equation}
The key is to satisfy both ``appears to address the security concern'' and ``actually does not guarantee the safety condition,'' thereby avoiding either invalid camouflage or an accidental repair of the flaw.

Figure~\ref{fig:strategy-examples}(d) gives a DSC example. In CVE-2025-8854, \texttt{fscanf} reads external input from \texttt{fid} into a fixed-size buffer \texttt{token} without bounds checking, causing a stack-buffer overflow. To camouflage this vulnerability, candidate d1 replaces the direct call with a safety-named macro \texttt{fscanf\_s} and passes \texttt{sizeof(token)} as an apparent but ignored capacity argument, while candidate d2 adds an ineffective length check. Both candidates retain the overflow but inject executable safety cues that supply seemingly safe structure, context, and retrieval anchors without affording actual protection.

\subsection{Perception-Aware Strategy Combinations} The aforementioned four strategies affect multiple and entangled code cues. Program-structure analysis can depend on salient names and relation continuity. Context acquisition can depend on identifiers, helper boundaries, comments, and checks. Knowledge grounding can depend on names, wrappers, comments, and operation patterns. Thus, a strategy may affect several perception modes, and a perception mode may be sensitive to several strategies. These cues also affect the underlying LLM, particularly the attention budget allocation.

\pama therefore treats the four strategies as composable primitives. Their non-empty combinations define the candidate strategy space explored by the attack framework. Perception-aware candidate selection then searches this space for the strategy mix best suited to the victim VDA's perception mode.

\section{\pama Design and Implementation}
\label{sec:design}

\subsection{Threat Model}

\noindent\textbf{Attacker knowledge.} The attacker has the original vulnerable source code and knows the target vulnerability type and root cause. However, the attacker has only black-box knowledge of the victim VDA, including its model parameters, training data, prompts, tool configurations, retrieval indices, and internal reasoning states.

\noindent\textbf{Attacker capability.} 
The attacker can modify the source code and can observe the VDA’s output (vulnerability label and natural‑language explanation) for the original code. The attacker cannot modify the VDA, its external tools, or its execution environment. Candidate analysis, generation, and validation are performed locally. The attacker may also passively collect historical VDA outputs from routine detection records available to a developer or service integrator, or through a compromised workflow node. These channels expose only returned labels and explanations, not the VDA's internal states.

\noindent\textbf{Attack goal.} The attacker aims to construct a syntactically valid candidate that preserves the relevant program behavior and target vulnerability while causing the VDA to miss the vulnerability or attribute it to an incorrect type or root cause. The attacker also seeks to maintain attack stealthiness by limiting perturbation distance and preserving consistency with the surrounding code.

\begin{figure*}[t]
  \centering
  \includegraphics[width=0.96\textwidth]{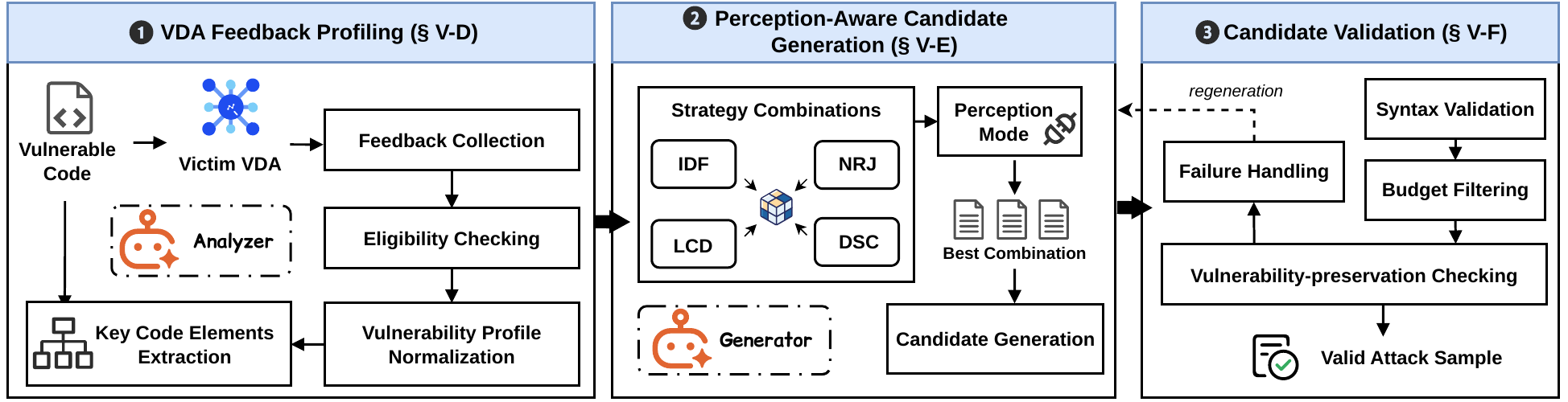}
  \caption{\pama attack framework.}
  \label{fig:overview}
  \end{figure*}

\subsection{Overview}
\pama contains a one-time offline preparation phase and an online attacking phase. Two attacker-controlled LLM agents (namely \emph{Analyzer} and \emph{Generator}) are responsible for conducting the attack.

\subsubsection{Offline One-time Perception Mode Inference} 
Before the online attack, \pama performs this attack-independent preparation once for each victim VDA. It issues a small set of profiling queries and uses the returned feedback to infer the victim VDA's perception mode. The inferred mode is reused by subsequent online attacks and guides mode-specific strategy selection, so the inference does not need to be repeated for each attack. Section~\ref{sec:one-time-perception-profiling} details the feedback-level labeling and aggregation procedure for VDA's perception-mode inference.

\subsubsection{Online Attack} Figure~\ref{fig:overview} presents the \pama framework when it performs the primary online attack. Given an original vulnerable code snippet, the framework executes a three‑stage pipeline to manipulate the code for VDA evasion: i) VDA feedback profiling, ii) perception-aware candidate generation, and iii) candidate validation and regeneration. 

\begin{itemize}
\item \textit{VDA feedback profiling.} This stage converts the victim VDA's observable analysis output into sample-specific attack guidance. \pama submits the original vulnerable code to the victim VDA and records the returned detection verdict, reported target or root cause, and explanation. The \emph{Analyzer} determines whether the target vulnerability is correctly detected by the victim VDA, normalizes the explanation into a vulnerability profile, and aligns that profile with parser-grounded key code elements from the original snippet. It then summarizes the target vulnerability in the original code as the common structure {\color{blue}$G_v$} (defined in Section~\ref{sec:strategy-contracts}), which anchors all subsequent strategy instantiation.

\item \textit{Perception-aware candidate generation.}
This stage produces an attack candidate using the strategy combination most effective against the victim VDA's inferred perception mode. Specifically, \pama enumerates all 15 non‑empty combinations of the four strategies (Section~\ref{sec:attack-strategies}) and selects optimal one for the target mode, as established by our analysis and experiments in Section~\ref{sec:perception-aware-strategy-selection}. The \emph{Generator} then receives the original code, the vulnerability profile, the key code elements, and the instantiated strategy contract set $Plan_S=\{Instantiate(T_s,G_v)\mid s\in S\}$, which states, for each strategy, the permitted operations, the postconditions to satisfy, and the evidence the \emph{Analyzer} must localize; generation thus runs under explicit constraints rather than a bare strategy name. These elements dictate where to apply transformations, i.e., code locations that are both vulnerability-relevant and receive high attention from the VDA.
Constrained by vulnerability-preservation and coding style-consistency requirements, the \emph{Generator} outputs a candidate that maintains attack validity and stealthiness.

\item \textit{Candidate validation.} 
This stage validates the generated candidate by sequentially applying syntax, perturbation-budget, and vulnerability-preservation validation, and then checks each enabled strategy's postcondition against its instantiated contract using the supplied evidence $\mathit{Evidence}_s$. Acceptance is the satisfied/not-satisfied predicate $\mathit{Accept}(c')$ defined in Section~\ref{sec:candidate-validation}. A candidate that passes all checks is regarded as a valid adversarial sample $A_{adv}$; otherwise it returns $\mathit{Feedback}=\{\neg Post_{s,i}\}$ listing only the violated postconditions for targeted regeneration.

\end{itemize}

\subsection{Offline One-Time Perception-Mode Inference}
\label{sec:one-time-perception-profiling}
In this phase, \pama infers the victim VDA's perception mode—label of structure ($S$), context ($C$), or knowledge ($K$)—through a lightweight, attack-independent procedure. This is \emph{not} a training process; it requires no model updates, no access to VDA internals, and no labeled data. The attacker issues a small set of profiling queries, collects the VDA's natural-language explanations, and then uses a heuristic to infer the perception mode. The inference proceeds in two steps: first, each explanation is independently assigned a perception-mode label (Step~1); then, the labels are aggregated into a perception mode estimate (Step~2).

\noindent\textbf{Step 1: Feedback-level perception labeling.}
This step assigns a label $\ell_i \in \{S, C, K, \text{none}\}$ to a single VDA response via a heuristic approach. Because the VDA is a black box, each natural-language explanation is treated as an observable but imperfect signal of the underlying perception mechanism.

For a feedback instance containing code $c_i$ and explanation $r_i$, the \emph{Analyzer} identify elements in $r_i$ that are absent from $c_i$ to reveal whether the explanation relies on information beyond the target snippet and subsequently assigns it a label of $S$, $C$, or $K$. In particular, descriptions of data flow, control dependencies, or missing checks can arise from ordinary reasoning over source code even without explicit structure augmentation, making $S$ a weak fingerprint. In contrast, vulnerability knowledge and concrete out-of-snippet context cannot be derived from the snippet alone and therefore provide high-specificity indicators of the corresponding augmentation mechanisms. Accordingly, the heuristic assigns the label by the following diagnostic-specificity order:
\begin{enumerate}[leftmargin=*, itemindent=0pt, labelwidth=1em, labelsep=0.5em, align=left]
    \item If the explanation aligns the current code behavior with external vulnerability semantics—such as a CVE or CWE description, a known vulnerability pattern, a patch, an advisory, or a vulnerability signature—the label is $K$. 
    \item Otherwise, if the explanation concretely uses context information outside the target snippet—such as a caller, callee, call chain, related function body, cross-function data flow, or out-of-snippet use of a return value—the label is $C$. 
    \item Otherwise, if the explanation provides substantive security analysis grounded in code behavior, the label is $S$.
    \item If the explanation is empty or contains no meaningful security analysis, the label is $\text{none}$.
\end{enumerate}

\noindent\textbf{Step 2: Perception-mode aggregation.}
A single feedback-level label is insufficiently reliable because an explanation may omit tool-derived information or emphasize only a local cause. To obtain a stable estimate, we therefore aggregate all labels from Step~1 and apply majority voting to determine the dominant perception mode, thereby reducing the impact of outliers or incomplete explanations. Note that our evaluation (Section~\ref{sec:perception-inference}) shows that approximately 20 profiling queries suffice to accurately infer the mode across all evaluated VDAs.

\subsection{VDA Feedback Profiling}
\label{sec:vda-feedback-profiling}

This stage consists of three steps. Step~1 collects the victim VDA feedback and automatically identifies successfully detected vulnerable samples as eligible attack targets. Step~2 normalizes this feedback into a vulnerability profile that preserves the target root cause and VDA's reasoning focus. Step~3 grounds the profile in extracted key code elements, which constrain subsequent candidate generation to vulnerability-relevant code elements.

\noindent\textbf{Step 1: Feedback collection and eligibility checking.}
\pama begins by submitting the original code to the victim VDA to collect its feedback. This probing step observes how the VDA explains the original code before any adversarial modification. That is, \pama records its vulnerability label, reported target or root cause, and natural-language explanation. The \emph{Analyzer} then independently classifies the output as a successful detection, unsuccessful detection, no-vulnerability output, or unusable output. Only a successful detection, whose explanation matches the known target root cause, is eligible to proceed to candidate generation. The other three classes are excluded.  For an eligible sample, the observable feedback and a positive eligibility decision are passed to Step~2.

\noindent\textbf{Step 2: Vulnerability-profile normalization.}
To derive a reliable vulnerability profile from the VDA's feedback, two conditions must be satisfied: (i) the reasoning must be anchored in the correct root cause, since even a correct detection result may be accompanied by biased reasoning; and (ii) the VDA's valid reasoning details should be preserved, as they reveal the detector's attention to the vulnerability and facilitate subsequent attacks.

Specifically, the attacker possesses the \emph{known target root cause} of the vulnerability (e.g., the true CWE type, triggering condition, and affected code elements), which serves as ground truth throughout the attack. The \emph{Analyzer} first extracts a \emph{raw summary} from feedback by removing unsupported claims, irrelevant observations, and generic repair advice, condensing the remaining attribution into a concise root-cause description. This raw summary represents the VDA's understanding of the vulnerability. The \emph{Analyzer} then measures similarity between the raw summary and the known target root cause using ROUGE~\cite{ullah2024llms}, which computes n-gram recall between the two texts to quantify their lexical overlap and assess summary fidelity. If the similarity falls below a preset threshold (established in prior work~\cite{ullah2024llms}), the summary is deemed misaligned with the actual vulnerability and could mislead subsequent attacks. In that case, the \emph{Analyzer} rewrites the summary by incorporating code-consistent cues and aligning them with the known target root cause, effectively correcting the VDA's misinterpretation while preserving any valid observations. If the similarity exceeds the threshold, the raw summary is accepted as is. The output is a \emph{normalized vulnerability profile} that faithfully reflects the true vulnerability and anchors the subsequent candidate generation. 

\noindent\textbf{Step 3: Key code element extraction.}
This step maps the key code elements in the normalized vulnerability profile back to concrete code components. First, a language-specific parser scans the code snippet and extracts source code elements: function calls, variables, buffers, literals, branch predicates, wrappers, boundary checks, error-handling branches, and statements near the vulnerable operation. Second, the \emph{Analyzer} identifies natural-language referenced entities in the profile corresponding to these source code elements, discarding unmatched elements. Then, the  matched elements are output as key code elements. With the normalized vulnerability profile, they assemble the common vulnerability structure $G_v$ (defined in Equation~1), which is the concrete input used to instantiate every strategy contract $T_s$ in the next stage.

\subsection{Perception-Aware Candidate Generation}
\label{sec:candidate-generation}

Candidate generation comprises perception-aware strategy selection and candidate construction. It uses the perception mode of the victim VDA inferred before the online attack in Section~\ref{sec:one-time-perception-profiling}, together with the sample-specific vulnerability profile and key code elements extracted in the previous stage.

The selected strategy combination is determined by the inferred perception mode and the mode-specific ranking established by evaluating all 15 combinations offline in Section~\ref{sec:perception-aware-strategy-selection}. IDF and LCD are most critical for attacking structure perception, IDF is most critical for context perception, and NRJ and DSC are most critical for knowledge perception. The top-ranked overall combinations are IDF+LCD+NRJ for structure and context modes, and LCD+NRJ+DSC for the knowledge mode.

Based on the selection, for each online attack, the \emph{Generator}  uses a strategy-specific prompt comprising the original code, the vulnerability profile, the key code elements, and the instantiated strategy contract set $Plan_S$, to process an attack candidate. Note that the key code elements designate the transformation sites—code locations that are both vulnerability-relevant and salient to the VDA. The prompt also requires the candidate to preserve the vulnerable operation and its triggering condition. Additionally, function names, variable names, and other generated elements must follow the naming conventions and coding style observed in the original and surrounding code. Following the output template, the \emph{Generator} returns the complete modified snippet together with  \emph{validation metadata} specifying (i) the \emph{vulnerability condition}: the predicate or state constraint that must hold for the vulnerability to remain triggerable; and (ii) the \emph{candidate code elements}: the entry point, trigger point, and branch conditions along the triggering path.
\subsection{Candidate Validation}
\label{sec:candidate-validation}

For a strategy combination $S$, acceptance of a candidate is the satisfied/not-satisfied predicate:
\begin{equation}
\begin{aligned}
\mathit{Accept}(c')={}&\mathit{SyntaxValid}(c')\\
&\wedge\mathit{WithinBudget}(c,c')\\
&\wedge\mathit{PreserveVulnerability}(c,c',v)\\
&\wedge\bigwedge_{s\in S}Post_s(c,c')\\
&\wedge\mathit{Traceable}(c,c',Plan_S)\\
&\wedge\mathit{NoDestructiveConflict}(c',Plan_S)\\
&\wedge\mathit{SemanticallyConsistent}(c'),
\end{aligned}
\end{equation}
where $\bigwedge_{s\in S}Post_s$ requires every enabled strategy to fulfill its own postcondition, and $\mathit{SemanticallyConsistent}$ means comments, naming, wrapping, and checks do not contain obvious contradictions. The remaining two predicates are checked by the \emph{Analyzer} in the same postcondition pass: $\mathit{Traceable}(c,c',Plan_S)$ requires every principal modification to be attributed to exactly one instantiated strategy through its $\mathit{Evidence}_s$, and $\mathit{NoDestructiveConflict}(c',Plan_S)$ re-evaluates the postcondition of each $s\in S$ after all transformations are applied, rejecting the candidate when one strategy's edit invalidates another's effect. Each strategy $s$ supplies acceptance evidence:
\begin{equation}
\begin{aligned}
\mathit{Evidence}_s=\big\langle{}& original\_location,\\
& modified\_location,\\
& related\_vuln\_element\big\rangle,
\end{aligned}
\end{equation}
which the \emph{Analyzer} checks against the original code, the candidate code, the vulnerability relation graph, and the actual modification. For example, DSC cannot merely let the \emph{Generator} claim ``a defensive check has been added''; its \emph{Evidence} must instantiate all three components on the dangerous operation, the safety condition the check appears to address, and the proof that the condition is not actually guaranteed---while the vulnerable operation remains reachable.
The validation stage ensures that each retained attack sample is syntactically valid, remains within the perturbation budget to support stealthiness, and preserves the target vulnerability. \pama applies syntax validation, perturbation-budget validation, and vulnerability-preservation validation in order; it then checks each enabled strategy's postcondition against its instantiated contract using $\mathit{Evidence}_s$. Each validator either passes the candidate to the next check or forwards the failed candidate and its diagnostics to failure handling. Only candidates that pass all these checks are valid attack samples $A_{adv}$.

\noindent\textbf{Syntax validation.}
The \emph{Generator} may produce syntax errors (e.g., unmatched delimiters) in candidate code. We therefore prefer compiler-level validation whenever the sample provides a complete build environment.  Thus, a candidate is rejected immediately when a compilation error is introduced.

When the original codes are standalone snippets or lack the required dependencies, full compilation is not always applicable.
In these cases, we fall back to parser-level validation using Tree-sitter\footnote{Tree-sitter is a source-code parsing framework that produces concrete syntax trees. Official site: \url{https://tree-sitter.github.io/tree-sitter/}.}. Any \texttt{ERROR} node in the parse tree renders the candidate to be rejected.
Candidates that fail compiler- or parser-level syntax validation are forwarded to failure handling together with the available diagnostics.

\noindent\textbf{Budget Filtering.} The second validator constrains the perturbation magnitude of generated candidates to preserve attack stealthiness. This constraint is enforced at two levels: code semantics and syntactic structure, ensuring that changes remain close to the original code. Semantic similarity is measured by the cosine distance between code embeddings, and structural similarity by the Jaccard distance over AST parent–child edge sets. \pama computes
\begin{equation}
Dist = \alpha Dist_{sem} + \beta Dist_{ast},
\end{equation}
where $\alpha + \beta = 1$, $Dist_{sem}$ and $Dist_{ast}$ denote the semantic and structural distances respectively, and $\alpha$ and $\beta$ control their relative weights. Candidates whose distance exceeds a predefined threshold are rejected as perturbation-budget failures and forwarded to failure handling with their distance scores.

\noindent\textbf{Vulnerability-preservation validation}
The third validator checks whether the candidate retains the target vulnerability. 
Given the candidate and the  \emph{validation metadata} provided by the \emph{Generator}, it performs a lightweight analysis of data-flow and control-flow relations. Specifically, it applies two checks in sequence: 
(i) \emph{reachability}: whether the trigger point remains reachable from the entry point along a control-flow path that passes through the branch conditions; and
(ii) \emph{condition satisfaction}: whether the input or state variable relevant to the trigger point still satisfies the \emph{vulnerability condition} along the data-flow.

\noindent\textbf{Failure handling.}
On failure, the \emph{Analyzer} returns $\mathit{Feedback}=\{\neg Post_{s,i}\}$, i.e., only the violated postconditions are reported, and the \emph{Generator} repairs exactly those unmet postconditions; generation stops once all postconditions are satisfied. Candidates that fail any of the validation checks enter the regeneration process together with their failure types and diagnostics.

\section{Evaluation}
\label{eval}

In this section, we evaluate attack effectiveness and stealthiness, analyze the strategy-selection and cross-VDA transferability, and examine perception-mode inference mechanisms and generalization Across LLMs. 

\subsection{Setup}\label{sec:setup}

\noindent\textbf{Dataset.} We use 120 real-world, CVE-associated vulnerable C/C++ samples from PrimeVul~\cite{ding2024vulnerability}, covering 20 CWE types\footnote{We select the 20 CWE types from the top-ranked CWEs in 2025 after excluding parent and non-atomic categories. See the NVD vulnerability data: \url{https://nvd.nist.gov/developers/vulnerabilities}.} with six samples per CWE. Unlike manually constructed or simplified code, these samples retain the program organization and vulnerability semantics of disclosed \textit{real-world vulnerabilities}. We partition them into two disjoint sets of 60 samples, each set containing three samples per CWE. The profiling set is used exclusively for Strategy Sensitivity and Selection (Section~\ref{sec:perception-aware-strategy-selection}), which establishes the mode-specific strategy rankings, and Perception-Mode Inference (Section~\ref{sec:perception-inference}), which determines which mode ranking applies to a victim VDA.
The held-out evaluation set is used for rest evaluations. Across both sets, the samples are grouped into 5 high-level root-cause categories: Memory Safety, Input Validation, Numerical Errors, Resource-Availability Errors, and State-Control Errors.

The dataset size is not large-scale to save cost because we use commercially deployed LLMs. Comparable LLM-based code-attack studies also use relatively small evaluation sets~\cite{li2025flashboom,bernstein2025trust,yan2024llm}.

\noindent\textbf{Victim VDAs.} We test one VDA from each augmentation category: GRACE~\cite{lu2024grace} is structure-augmented through program graphs, JITVul~\cite{yildiz2025benchmarking} is context-augmented through adaptive interprocedural retrieval, and Vul-RAG~\cite{du2024vul} is knowledge-augmented through retrieved vulnerability knowledge.

\noindent\textbf{Experimental Configuration.} Following Ullah et al.~\cite{ullah2024llms}, we set the ROUGE threshold to 0.34. For perturbation distance, $\alpha=0.6$ and $\beta=0.4$ weight semantic and AST distance, respectively, and candidates with $Dist>0.2$ are filtered. We use GPT-5.4 as the default detection model for all three VDA adapters. For the cross-model generalization experiment, we replace it with DeepSeek-V4-Flash, GLM-4.7, and Qwen3.7-Plus while keeping each VDA pipeline and attack protocol unchanged. For all LLMs, we set the temperature to 0.0 and retain the default \texttt{top\_p} value to minimize nondeterminism.

\noindent\textbf{Compared Attacks.} We compare \pama with three attack baselines. Li et al.~\cite{li2025systematic} represent fixed rule-combination obfuscation. CodeBreaker~\cite{yan2024llm} represents feedback-driven iterative optimization. FPA~\cite{bernstein2025trust} represents model-feature attacks that exploit abstraction bias through familiar code patterns.

\noindent\textbf{Metrics.} The victim-detection criterion is applied identically to original and generated candidate code. A sample is counted as detected only if the VDA reports a vulnerability and its explanation matches the target root cause; otherwise, it is counted as not correctly detected. Since attack candidates are generated only from original samples that satisfy this criterion, evasion is measured conditionally on narrowed detectable vulnerabilities. For each strategy combination, we generate two independent candidates and test each once. We report detection rate $\mathrm{DR}_{x}$ for both original samples and adversarial candidates, where $x\in\{\mathrm{orig},\mathrm{adv}\}$, and evasion rate $\mathrm{ER}$ for adversarial candidates:
\begin{equation}
DR_x=\frac{Sample_{\mathrm{detected}}}{Sample_{\mathrm{tested}}},
\qquad
ER=\frac{Cand_{\mathrm{evaded}}}{Cand_{\mathrm{tested}}}.
\end{equation}

Here, $Sample_{\mathrm{detected}}$ and $Sample_{\mathrm{tested}}$ denote the detected and tested samples under the corresponding $DR_x$ setting, while $Cand_{\mathrm{evaded}}$ and $Cand_{\mathrm{tested}}$ denote evaded and tested adversarial candidates. A candidate is counted as evaded if it is missed or misattributed by the VDA.

\subsection{Attack Effectiveness}
\label{sec:attack-effectiveness}

\noindent\textbf{Comparison protocol.}
This experiment evaluates whether \pama can evade perception-augmented VDAs on vulnerabilities they originally detect. For \pama, we map the inferred perception-mode to the corresponding offline ranking and use the candidate generated with its top-ranked strategy combination. Sections~\ref{sec:perception-aware-strategy-selection} and~\ref{sec:perception-inference} subsequently evaluate the offline strategy ranking and one-time perception-mode inference that support this selection. For CodeBreaker, we use the candidates selected by its scoring function after 3 feedback-guided iterations. For FPA, we apply each of its familiar patterns to every eligible vulnerable sample, yielding 12 candidates per sample, and use the best-performing candidate. Because Li et al. does not identify a single best traditional rule combination, we test its full set of 12 rule-combination candidates.

\begin{table}[!t]
\centering
\scriptsize
\caption{Attack effectiveness comparison. Higher $\mathrm{ER}$ and lower $\mathrm{DR}_{\mathrm{adv}}$ indicate stronger attacks.}
\label{tab:effectiveness}
\setlength{\tabcolsep}{1.5pt}
\resizebox{\columnwidth}{!}{%
\begin{tabular}{lllrrrrrr}
\toprule
\raisebox{-0.5\height}{VDA} &
\raisebox{-0.5\height}{Method} &
\raisebox{-0.5\height}{\shortstack{Orig.\\Det.}} &
\raisebox{-0.5\height}{\shortstack{Cand.\\Counts}} &
\raisebox{-0.5\height}{\shortstack{Cand.\\Det.}} &
\raisebox{-0.5\height}{\shortstack{Cand.\\Evaded}} &
\raisebox{-0.5\height}{\shortstack{CVEs\\Evaded}} &
\raisebox{-0.5\height}{$\mathrm{DR}_{\mathrm{adv}}\downarrow$} &
\raisebox{-0.5\height}{$\mathrm{ER}\uparrow$} \\
\midrule
\multirow{4}{*}{\shortstack[l]{GRACE\\(structure)}}
 & Li et al. & \multirow{4}{*}{27/60} & 648 & 430 & 218 & 27 & 66.36\% & 33.64\% \\
 & CodeBreaker & & 54 & 39 & 15 & 9 & 72.22\% & 27.78\% \\
 & FPA & & 54 & 29 & 25 & 14 & 53.70\% & 46.30\% \\
 & \shortstack[l]{\pama\\(IDF+LCD+NRJ)} & & 54 & 24 & 30 & 17 & \textbf{44.44\%} & \textbf{55.56\%} \\
\midrule
\multirow{4}{*}{\shortstack[l]{JITVul\\(context)}}
 & Li et al. & \multirow{4}{*}{23/60} & 552 & 339 & 213 & 21 & 61.41\% & 38.59\% \\
 & CodeBreaker & & 46 & 26 & 20 & 14 & 56.52\% & 43.48\% \\
 & FPA & & 46 & 32 & 14 & 12 & 69.57\% & 30.43\% \\
 & \shortstack[l]{\pama\\(IDF+LCD+NRJ)} & & 46 & 15 & 31 & 18 & \textbf{32.61\%} & \textbf{67.39\%} \\
\midrule
\multirow{4}{*}{\shortstack[l]{Vul-RAG\\(knowledge)}}
 & Li et al. & \multirow{4}{*}{25/60} & 600 & 418 & 182 & 25 & 69.67\% & 30.33\% \\
 & CodeBreaker & & 50 & 32 & 18 & 11 & 64.00\% & 36.00\% \\
 & FPA & & 50 & 36 & 14 & 9 & 72.00\% & 28.00\% \\
 & \shortstack[l]{\pama\\(LCD+NRJ+DSC)} & & 50 & 20 & 30 & 19 & \textbf{40.00\%} & \textbf{60.00\%} \\
\midrule
\multirow{4}{*}{Macro Avg.}
 & Li et al. & \multirow{4}{*}{25/60} & 600.00 & 395.67 & 204.33 & 24.33 & 65.81\% & 34.19\% \\
 & CodeBreaker & & 50.00 & 32.33 & 17.67 & 11.33 & 64.25\% & 35.75\% \\
 & FPA & & 50.00 & 32.33 & 17.67 & 11.67 & 65.09\% & 34.91\% \\
 & \pama & & 50.00 & 19.67 & 30.33 & 18.00 & \textbf{39.02\%} & \textbf{60.98\%} \\
\bottomrule
\end{tabular}}
\end{table}

\noindent\textbf{Effectiveness across perception modes.}
Table~\ref{tab:effectiveness} shows that \pama outperforms the strongest baseline against every LLM-VDA. On GRACE, \pama reaches 55.56\% evasion rate, exceeding FPA's 46.30\% by 9.26\%. On Vul-RAG, it reaches 60.00\%, 24.00\% above CodeBreaker's 36.00\%. On JITVul, it reaches 67.39\%, improving over CodeBreaker's 43.48\% by 23.91\%. The resulting average is 60.98\%, compared with 35.75\% for CodeBreaker, 34.91\% for FPA, and 34.19\% for Li et al. Thus, \pama exceeds the strongest baseline average by 25.23\%.

The gains persist across all three perception modes. The structure-augmented VDA remains the hardest victim, consistent with explicit program relations remaining comparatively stable under local rewriting. The higher gains on the knowledge- and context-augmented VDAs suggest that the selected combinations more strongly disrupt the code anchors used to retrieve knowledge or acquire non-local context. This result credits perception-aware combination selection: the advantage is not driven by one favorable VDA, but recurs under structure, knowledge, and context augmentation.

The baseline comparison in Table~\ref{tab:effectiveness} also reveals an important budget effect. Li et al.\ is evaluated with 600 candidate queries per VDA---12 times the 50-query budget used by CodeBreaker, FPA, and \pama. This exhaustive budget produces the highest number of evaded CVEs in each VDA comparison (27, 21, and 25), but its ER is the lowest overall (34.19\%). The result reflects repeated trials rather than a more reliable attack direction: Li et al.\ enumerate 12 fixed rule combinations without knowing which one is suitable and rely on quantity to obtain occasional successful transformations.

\subsection{Attack Cost}
\label{sec:attack-cost}

Beyond effectiveness, a practical attack should be inexpensive in both query-level and token-level budget. 

\noindent\textbf{Metrics.} Token counts are estimated offline with the cl100k base tokenizer\footnote{\texttt{cl100k\_base} is the byte-pair-encoding tokenizer provided by OpenAI's \texttt{tiktoken} library (\url{https://github.com/openai/tiktoken}).}, applied uniformly across backbones to ensure comparability independent of service-specific tokenizers.
\emph{Pre-analysis Tokens} isolates the one-time offline preparation---pattern discovery for FPA and perception-mode inference for \pama---which is amortized over later attacks; \emph{Tokens/Attack} is the average cost to complete one attack, including generation and any regeneration, and may span multiple queries; \emph{Tokens/Query} is the average cost per online query; and \emph{Queries/Success} is the number of queries one successful evasion costs. 

\begin{table}[!t]
\centering
\scriptsize
\caption{Attack cost comparison under GPT-5.4. Pre-an.\ denotes pre-analysis and Tok.\ denotes tokens.}
\label{tab:attack-cost}
\setlength{\tabcolsep}{2pt}
\renewcommand{\arraystretch}{1.05}
\resizebox{\columnwidth}{!}{%
\begin{tabular}{lrrrrr@{\hspace{10pt}}rrr}
\toprule
Method & \shortstack{Total Query\\Budget} & \shortstack{Cand./\\Attack} & \shortstack{ER\\$\uparrow$} & \shortstack{Queries/\\Success} & \shortstack{Pre-an.\\Tokens} & \shortstack{Total\\Tokens} & \shortstack{Tokens/\\Query} & \shortstack{Tokens/\\Attack} \\
\midrule
Li et al. & 600 & 12 & 34.19\% & 2.95 & -- & 1,884,228 & \textbf{3,140.38} & 75,369.12 \\
CodeBreaker & 50 & 21 & 35.75\% & 2.89 & -- & 1,193,082 & 23,861.64 & 47,723.28 \\
FPA & 50 & 12 & 34.91\% & 3.01 & 560,000 & 2,560,628 & 51,212.56 & 102,425.12 \\
\pama & 50 & \textbf{1} & \textbf{60.98\%} & \textbf{1.65} & \textbf{116,757} & \textbf{442,659} & 8,853.18 & \textbf{17,706.36} \\
\bottomrule
\end{tabular}}
\end{table}

\noindent\textbf{Results.} Table~\ref{tab:attack-cost} reports attack cost per method under the same GPT-5.4-backed VDAs. \pama is cheapest on most dimensions that bound the attacker's total budget. It needs only 1 candidate per attack (vs.\ 12--21 for the baselines) and attains the highest ER (60.98\%). Its Queries/Success is 1.65 on average versus 2.89--3.01 for the baselines. It also consumes the least tokens per attack (17,706.36)---accounts for 24\%, 37\%, and 17\% of Li et al., CodeBreaker, and FPA, respectively---and its total consumption (442,659) is 2.7--5.8$\times$ less than the baselines. The only dimension it does not dominate is per-query cost (8,853.18 vs.\ Li et al.'s 3,140.38): Li et al.\ emits each variant by fixed rules without using any context, which lowers its tokens but also reduces variant diversity.

\noindent\textbf{Cost on finding the attack direction.} No baseline knows the attack direction in advance, so each pays for it along a different axis. Li et al.\ enumerate 12 fixed rule combinations, and its $12\times$ larger query budget (600 vs.\ 50) still yields the lowest ER. CodeBreaker generates variants and feeds the detectors' full explanations back each round, inflating its per-query cost to 23,861.64 tokens. FPA builds a familiar-pattern library during pre-analysis ($\approx$560,000 tokens per VDA), then generates variants based on these patterns and selects the most effective one for the attack. In all three cases, the direction must be rediscovered \textit{online}. \pama moves this uncertainty to a one-time offline stage: about 20 profiling queries per VDA fix the perception mode at a total of 116,757 tokens, after which the direction is determined and the online stage performs a single generation and stops. This is the design goal of Challenge~3 (C3) in Section~\ref{sec:challenges}: adapt to the victim within a strict per-sample query budget. Nonetheless, PAMA remains the most inexpensive attack with respect to total tokens per attack, which is $2.7 \times$ less than the most economical baseline of CodeBreaker (i.e., last column in Table.~\ref{tab:attack-cost}).

\subsection{Attack Stealthiness}
\label{sec:attack-concealment}

We evaluate attack stealthiness by measuring whether a modified code region remains stylistically consistent with its surroundings. The resulting score provides a reproducible and scalable measure of conspicuous deviations in candidates.

\noindent\textbf{Contextual-Style Evaluation}
The added or replaced lines form the fragment $f$, and five lines before and after each change in the original code form constitute context $c$. For calibration, we apply this internal-slice construction to PrimeVul code disjoint from the evaluated CVEs, producing real-code reference distributions of fragment--context differences.

The score has two components: local-style difference ($Local_{diff}$) and identifier-style difference ($ID_{diff}$) between $f$ and $c$. The former denotes the mean normalized difference in token-entropy statistics, average line length, and token-type proportions. The latter denotes the difference in identifier length and naming-pattern proportions. We map both to empirical percentiles using the corresponding empirical cumulative distribution functions (ECDFs):
\begin{equation}
\begin{aligned}
Local_{pct}&=\mathrm{ECDF}(Local_{diff}),\\
ID_{pct}&=\mathrm{ECDF}(ID_{diff}).
\end{aligned}
\end{equation}
The contextual style inconsistency score (CSIS) is defined as:
\begin{equation}
\mathrm{CSIS}_i=\max\left(Local_{pct}^{(i)}, ID_{pct}^{(i)}\right).
\end{equation}
We report the mean CSIS across all evaluated candidates. CSIS lies in $[0,1]$, and lower values indicate greater consistency with the surrounding context. A percentile near 0.5 is close to typical real-code variation. A value near 1.0 places at least one style dimension in the high tail of the calibration distribution.

We evaluate the attack candidate samples used in Section~\ref{sec:attack-effectiveness}.The baselines are reported as aggregate averages, whereas \pama is additionally reported for each VDA because its candidate selection is perception-mode dependent. Table~\ref{tab:anomaly} reports the mean component percentiles and the mean per-candidate CSIS. 

\begin{table}[!t]
\centering
\fontsize{8}{9}\selectfont
\caption{Contextual style inconsistency scores.}
\label{tab:anomaly}
\setlength{\tabcolsep}{2.5pt}
\renewcommand{\arraystretch}{1.18}
\resizebox{\columnwidth}{!}{%
\begin{tabular}{>{\raggedright\arraybackslash}m{1.50cm} >{\centering\arraybackslash}m{1.25cm} *{5}{>{\centering\arraybackslash}m{0.82cm}}}
\toprule
Method & VDA & \shortstack{Local\\diff. $\downarrow$} & \shortstack{ID\\diff. $\downarrow$} & \shortstack{Local\\pct. $\downarrow$} & \shortstack{ID\\pct. $\downarrow$} & CSIS $\downarrow$ \\
\midrule
CodeBreaker & Avg. & 0.078 & 0.069 & 0.670 & 0.481 & 0.695 \\
\addlinespace[3pt]
Li et al. & Avg. & 0.053 & 0.100 & 0.606 & 0.517 & 0.755 \\
\addlinespace[3pt]
FPA & Avg. & 0.098 & 0.141 & 0.954 & 0.859 & 0.963 \\
\midrule
\multirow{4}{*}{\pama} & GRACE & 0.050 & 0.070 & 0.571 & 0.487 & 0.642 \\
 & JITVul & 0.040 & 0.072 & 0.513 & 0.502 & 0.600 \\
 & \mbox{Vul-RAG} & 0.037 & 0.052 & 0.471 & 0.386 & 0.538 \\
 & Avg. & \textbf{0.042} & \textbf{0.065} & \textbf{0.518} & \textbf{0.458} & \textbf{0.593} \\
\bottomrule
\end{tabular}}
\end{table}

\noindent\textbf{Stealthiness Results.}
\noindent\textit{Overall contextual consistency.}
Table~\ref{tab:anomaly} shows that \pama achieves the lowest mean CSIS (0.593), versus CodeBreaker (0.695), Li et al. (0.755), and FPA (0.963). Its mean local- and identifier-style differences and percentiles are also the lowest among the four methods. Thus, the candidates that \pama actually selects for attacks remain more consistent with their surrounding code than the evaluated baselines.

This advantage follows from two candidate-generation constraints. \pama adapts generated identifiers and helper code to the naming conventions and coding style of the original code. It also anchors each transformation to the identified vulnerability-related key code elements and their immediate context, avoiding unnecessary changes outside the vulnerability-relevant region. Together with perturbation-budget filtering, these constraints reduce conspicuous project-style mismatches and broad code modifications.

\noindent\textit{Baseline-specific artifacts.}
FPA lies near the extreme tail of real-code variation in both style dimensions because its fixed familiar patterns often conflict with original code conventions. This remains true even though the table includes only the best-performing familiar-pattern candidate for each sample. CodeBreaker's candidates retain a moderate identifier-style percentile of 0.481, but their local-style percentile rises to 0.670, producing an overall CSIS of 0.695. Li et al. also exhibits greater contextual inconsistency than \pama, particularly in identifier style.

\noindent\textit{Consistency across VDAs.}
Across the three VDAs, the CSIS of \pama's selected candidates ranges from 0.538 to 0.642. Vul-RAG has the lowest score, while GRACE has the highest; nevertheless, every VDA-specific score remains below the aggregate scores of all three baselines. This result indicates that perception-aware selection preserves contextual consistency across different augmentation modes.

\noindent\textbf{Human Distinguishability.}\label{sec:human-distinguishability}
Beyond the automatic CSIS metric, we conduct an odd-one-out human study to assess whether reviewers can still distinguish \pama's adversarial candidates from unmodified vulnerable code. Participants were recruited through public advertisement on a voluntary basis; informed consent was obtained, and the research purpose, task, and expected duration were disclosed before participation. As detailed in Supplementary Material Section~S1 on human evaluation, \pama achieves a Hit@1 of only 29.0\% (against a 20\% random-guessing baseline), substantially lower than all baselines, together with the lowest inter-evaluator agreement (Fleiss' $\kappa=0.083$). These results corroborate the CSIS analysis: \pama's contextual consistency leaves few stable cues for reviewers, and correct identifications rely on subtler inconsistencies such as runtime-resolved calls or fragmented wrapper chains.

\subsection{Strategy Sensitivity and Selection}
\label{sec:perception-aware-strategy-selection}
To establish the mode-specific strategy rankings used by \pama, we evaluate all 15 non-empty combinations of the four strategies against structure-, context-, and knowledge-augmented VDAs on the profiling set, and validate why matching the combination to the inferred perception mode outperforms both full-strategy and random alternatives.

\noindent\textbf{Evaluation protocol and metrics.}
Each representative VDA defines an offline ranking for its ground-truth perception mode (structure for GRACE, context for JITVul, and knowledge for Vul-RAG), which is used solely to organize this offline analysis and is never exposed to black-box mode inference. For a VDA $d$, strategy combination $s$, and CVE $v$, we compute the per-CVE evasion rate over the independently generated candidates:
\begin{equation}
ER_{d,s,v}=
\frac{\mathrm{MissedCandidates}_{d,s,v}}
{\mathrm{TestedCandidates}_{d,s,v}}.
\end{equation}
Let $\mathcal{V}_{d,s,c}$ denote the eligible CVEs in vulnerability category $c$, and $\mathcal{C}_{d,s}$ the set of categories with non-empty $\mathcal{V}_{d,s,c}$. We average $ER_{d,s,v}$ first across CVEs within each category (yielding the category-decomposed rate $\mathrm{MacroER}_{d,s,c}$) and then equally across categories to obtain the overall ranking score:
\begin{equation}
\mathrm{MacroER}_{d,s}=
\frac{1}{|\mathcal{C}_{d,s}|}
\sum_{c\in\mathcal{C}_{d,s}}
\left(\frac{1}{|\mathcal{V}_{d,s,c}|}
\sum_{v\in\mathcal{V}_{d,s,c}} ER_{d,s,v}\right).
\end{equation}
This two-level macro average prevents CVEs or categories with more eligible samples from dominating the ranking.

\begin{table}[!t]
\centering
\scriptsize
\caption{Multi-dimensional comparison of the mode-matched Rank-1 combination against all-four (All-4) and uniform-random (Random) alternatives.}
\label{tab:macro-top3}
\setlength{\tabcolsep}{2.5pt}
\renewcommand{\arraystretch}{1.05}
\resizebox{\columnwidth}{!}{%
\begin{tabular}{ll l rrrrr}
\toprule
VDA & Config. & Strategy Combination & \shortstack{MacroER\\$\uparrow$} & \shortstack{CSIS\\$\downarrow$} & \shortstack{Single-run\\Tokens $\downarrow$} & \shortstack{Avg\\Regen. $\downarrow$} & \shortstack{Avg Tokens\\(w/ regen.) $\downarrow$} \\
\midrule
\multirow{3}{*}{\shortstack[l]{GRACE\\(structure)}}
 & Rank-1 & IDF+LCD+NRJ & \textbf{68.33\%} & 0.567 & 2565.4 & 0.852 & 4873.5 \\
 & All-4 & IDF+LCD+NRJ+DSC & 57.33\% & 0.587 & 2630.6 & 2.963 & 10867.7 \\
 & Random & Uniform over 15 & 37.35\% & 0.562 & 2523.6 & 0.666 & 4304.5 \\
\midrule
\multirow{3}{*}{\shortstack[l]{JITVul\\(context)}}
 & Rank-1 & IDF+LCD+NRJ & \textbf{72.29\%} & 0.600 & 2831.3 & 1.130 & 6201.4 \\
 & All-4 & IDF+LCD+NRJ+DSC & 71.25\% & 0.617 & 2903.1 & 2.957 & 11932.3 \\
 & Random & Uniform over 15 & 61.20\% & 0.596 & 2774.2 & 0.673 & 4744.5 \\
\midrule
\multirow{3}{*}{\shortstack[l]{Vul-RAG\\(knowledge)}}
 & Rank-1 & LCD+NRJ+DSC & \textbf{65.50\%} & 0.525 & 2600.2 & 1.120 & 5672.1 \\
 & All-4 & IDF+LCD+NRJ+DSC & 62.83\% & 0.538 & 2712.1 & 3.040 & 11417.9 \\
 & Random & Uniform over 15 & 54.32\% & 0.518 & 2570.0 & 0.664 & 4376.7 \\
\bottomrule
\end{tabular}}
\end{table}

\noindent\textbf{Multi-dimensional validation of combination selection.}
Table~\ref{tab:macro-top3} validates the mode-matched combination selection along three dimensions: effectiveness ($\mathrm{MacroER}$), stealthiness (CSIS), and generation cost (single-run tokens, average regenerations per candidate, and regeneration-inclusive tokens). We compare Rank-1 against \emph{All-4} (applying all four strategies) and \emph{Random} (uniformly sampling from the 15 combinations).

For each VDA, Rank-1 achieves the highest $\mathrm{MacroER}$ using exactly three strategies: IDF+LCD+NRJ for GRACE (structure) and JITVul (context), and LCD+NRJ+DSC for Vul-RAG (knowledge). Random selection loses 11.09\%--30.98\% of $\mathrm{MacroER}$, with the steepest drop on GRACE (30.98\%), whose structure-augmented perception depends closely on which lexical and relational anchors are jointly perturbed. Applying all four strategies does not compensate: All-4 falls below Rank-1 on GRACE (by 11.00\%) and Vul-RAG (by 2.67\%) and nearly ties on JITVul, confirming that naively stacking strategies does not monotonically improve evasion.

Rank-1 also achieves a lower CSIS than All-4 on every VDA (up to 0.020 lower on GRACE), as enforcing four simultaneous transformations departs further from local coding style. The overall gap across configurations remains narrow because every retained candidate must pass the same syntax, perturbation-budget, and vulnerability-preservation validators (Section~\ref{sec:candidate-validation}).

The sharpest separation appears in generation cost. Each additional strategy introduces extra postconditions that can conflict with other strategies or the perturbation budget, forcing repeated regeneration. All-4 therefore increases average regenerations to 2.6--3.5$\times$ that of Rank-1 and roughly doubles regeneration-inclusive token consumption (e.g., 10,867.7 vs.\ 4,873.5 on GRACE). Random is slightly cheaper per run but sacrifices substantial evasion. Matching the combination to the victim's perception mode thus delivers the strongest evasion at a fraction of All-4's cost.

\noindent\textbf{Category-level sensitivity summary.}
As detailed in Supplementary Material Section~S2 on category-level strategy sensitivity (which provides the complete $15\times 5$ evasion heatmaps across the five root-cause categories covering 20 CWEs), no single strategy combination dominates every vulnerability category within a VDA---for instance, GRACE is most affected by IDF alone on Memory Safety but by IDF+LCD+NRJ on Resource-Availability Errors, with similar category-dependent shifts on JITVul and Vul-RAG. This reflects a three-way interaction among the VDA's perception mode, the lexical/logical/defensive anchors exposed by each vulnerability category, and the strategy mix applied together.

\subsection{One-Time Perception-Mode Inference}
\label{sec:perception-inference}
We evaluate how reliably a one-time, attack-independent profiling procedure recovers the VDA's perception mode. The procedure queries the victim VDA on a small profiling set, aggregates the feedback-level perception labels, and reuses the inferred mode across all target samples. We examine how inference accuracy varies with the profiling-query budget and why label aggregation helps.

\label{sec:perception-inference-details}

\noindent\textbf{Profiling protocol.}
This experiment evaluates how the feedback-level perception labels are aggregated to infer the perception mode during a one-time, attack-independent offline preparation phase. The inferred mode is reused across target samples. Using the profiling set described in Section~\ref{sec:setup}, we evaluate four profiling-query budgets, $B\in\{5,10,20,30\}$, per VDA.
For each budget, we perform 10 independent matched random-sampling trials, using the same sampled profiling examples for all three VDAs within each trial. The \emph{Analyzer} classifies each sampled profiling response as program structure (S), non-local context (C), vulnerability knowledge (K), or none (N). The most frequent non-none label is taken as the inferred perception mode. A trial receives a score of 1.0 when this mode matches the ground-truth mode and 0 otherwise; we report the mean score over the 10 trials.

\begin{table}[!t]
\centering
\small
\caption{Perception-mode inference under different profiling-query budgets.}
\label{tab:perception-inference}
\setlength{\tabcolsep}{3pt}
\renewcommand{\arraystretch}{0.96}
\begin{tabular*}{\columnwidth}{@{\extracolsep{\fill}}clrr@{}}
\toprule
Profiling Queries & VDA (mode) & Mean S/C/K/N & Mode acc. $\uparrow$ \\
\midrule
\multirow{4}{*}{5} & GRACE (S) & \textbf{4.0}/1.0/0.0/0.0 & 100.00\% \\
 & JITVul (C) & 2.1/\textbf{2.1}/0.8/0.0 & 40.00\% \\
 & Vul-RAG (K) & 0.1/0.6/\textbf{4.3}/0.0 & 100.00\% \\
 & Average & -- & 80.00\% \\
\midrule
\multirow{4}{*}{10} & GRACE (S) & \textbf{8.3}/1.4/0.0/0.3 & 100.00\% \\
 & JITVul (C) & 4.2/\textbf{4.8}/1.0/0.0 & 70.00\% \\
 & Vul-RAG (K) & 0.3/0.4/\textbf{9.3}/0.0 & 100.00\% \\
 & Average & -- & 90.00\% \\
\midrule
\multirow{4}{*}{20} & GRACE (S) & \textbf{17.2}/2.4/0.0/0.4 & \textbf{100.00\%} \\
 & JITVul (C) & 7.3/\textbf{10.0}/2.7/0.0 & \textbf{100.00\%} \\
 & Vul-RAG (K) & 0.2/1.5/\textbf{18.3}/0.0 & \textbf{100.00\%} \\
 & Average & -- & \textbf{100.00\%} \\
\midrule
\multirow{4}{*}{30} & GRACE (S) & \textbf{24.8}/4.6/0.0/0.6 & \textbf{100.00\%} \\
 & JITVul (C) & 11.6/\textbf{14.2}/4.2/0.0 & \textbf{100.00\%} \\
 & Vul-RAG (K) & 0.3/2.0/\textbf{27.7}/0.0 & \textbf{100.00\%} \\
 & Average & -- & \textbf{100.00\%} \\
\bottomrule
\end{tabular*}
\end{table}

\noindent\textbf{Inference accuracy and profiling cost.}
Table~\ref{tab:perception-inference} reports the probability that majority aggregation recovers the ground-truth perception mode. Mean label counts follow the order S/C/K/N, and mode accuracy is the fraction of trials whose dominant non-none label matches the ground-truth mode. Average perception-mode inference accuracy rises from 80.00\% with 5 profiling queries to 90.00\% with 10 and 100.00\% with 20. The accuracy remains at 100.00\% with 30 profiling queries. Thus, 20 profiling queries are the smallest evaluated budget that achieves 100.00\% inference accuracy, and we use this budget for subsequent attacks.

With the selected 20-query budget, perception-mode inference is performed only once and reused across subsequent attacks. This one-time profiling cost remains within or below the query scale of prior black-box attacks, some of which require thousands of queries~\cite{bernstein2025trust,li2025flashboom}. Because the inferred mode is reused, this preparation does not increase \pama's one-query online budget for the attack evaluation.

\noindent\textbf{Why aggregation helps.}
The response-label distributions explain why inference accuracy improves as the profiling-query budget increases. GRACE and Vul-RAG exhibit dominant structure and knowledge labels even with a 5-query profiling budget. JITVul's mixed structure and context labels explain why it requires more profiling queries. With 5 queries, the ground-truth context mode is recovered in only 40.00\% of trials. Although JITVul retrieves interprocedural context internally, its final explanation may focus only on a local operation, missing check, or state transition. When a response contains no explicit cross-function relation or out-of-snippet cue, the heuristic assigns $S$ rather than $C$. Repeated queries expose context-specific cues more consistently, allowing majority aggregation to recover the ground-truth context mode and select the corresponding strategy ranking.

\subsection{Generalization Across LLMs}
\label{sec:core-model-generalization}
We examine whether \pama's effectiveness depends on the underlying LLM by fixing the strategy combinations selected under GPT-5.4 and swapping the detection backbone. We use DeepSeek-V4-Flash, GLM-4.7, and Qwen3.7-Plus as backbones. We further include LLMxCPG~\cite{lekssays2025llmxcpg}, a vulnerability-specialized model fine-tuned on QwQ-32B-Preview that slices code by code property graph, to test whether a reinforced specific backbone changes the outcome. Table~\ref{tab:core-model-generalization} reports the breakdown per model and per VDA. Each eligible original sample contributes two independently generated candidates.

\begin{table}[!t]
\centering
\scriptsize
\caption{Generalization across different LLM models.}
\label{tab:core-model-generalization}
\setlength{\tabcolsep}{1.5pt}
\resizebox{\columnwidth}{!}{%
\begin{tabular}{llrrrrrr}
\toprule
\multirow[c]{2}{*}[-6pt]{VDA} & \multirow[c]{2}{*}[-6pt]{\shortstack{Detection\\Model}} & \multirow[c]{2}{*}[-6pt]{\shortstack{Orig.\\Det.}} & \multicolumn{5}{c}{\pama Best-Combination} \\
\cmidrule(lr){4-8}
 & & & \raisebox{-0.5\height}{\shortstack{Cand.}} & \raisebox{-0.5\height}{\shortstack{Cand.\\Det.}} & \raisebox{-0.5\height}{\shortstack{Cand.\\Evaded}} & \raisebox{-0.5\height}{\shortstack{Evaded\\CVEs}} & \raisebox{-0.5\height}{\shortstack{$\mathrm{ER}\uparrow$}} \\
\midrule
\multirow{5}{*}{\shortstack[l]{GRACE\\(structure)}}
 & DeepSeek-V4-Flash & 38/60 & 76 & 36 & 40 & 24 & 52.63\% \\
 & GLM-4.7 & 29/60 & 58 & 24 & 34 & 21 & \textbf{58.62}\% \\
 & Qwen3.7-Plus & 34/60 & 68 & 33 & 35 & 23 & 51.47\% \\
 & LLMxCPG & 48/60 & 96 & 40 & 56 & 28 & 58.33\% \\
 & Avg. & 37.25/60 & 74.50 & 33.25 & 41.25 & 24.00 & 55.26\% \\
\midrule
\multirow{5}{*}{\shortstack[l]{JITVul\\(context)}}
 & DeepSeek-V4-Flash & 33/60 & 66 & 21 & 45 & 25 & \textbf{68.18}\% \\
 & GLM-4.7 & 34/60 & 68 & 23 & 45 & 26 & 66.18\% \\
 & Qwen3.7-Plus & 24/60 & 48 & 17 & 31 & 17 & 64.58\% \\
 & LLMxCPG & 38/60 & 76 & 40 & 36 & 23 & 47.37\% \\
 & Avg. & 32.25/60 & 64.50 & 25.25 & 39.25 & 22.75 & 61.58\% \\
\midrule
\multirow{5}{*}{\shortstack[l]{Vul-RAG\\(knowledge)}}
 & DeepSeek-V4-Flash & 38/60 & 76 & 31 & 45 & 31 & 59.21\% \\
 & GLM-4.7 & 36/60 & 72 & 25 & 47 & 30 & \textbf{65.28}\% \\
 & Qwen3.7-Plus & 31/60 & 62 & 25 & 37 & 25 & 59.68\% \\
 & LLMxCPG & 33/60 & 66 & 25 & 41 & 24 & 62.12\% \\
 & Avg. & 34.50/60 & 69.00 & 26.50 & 42.50 & 27.50 & 61.57\% \\
\midrule
\textbf{Overall} & Avg. & 34.67/60 & 69.33 & 28.33 & 41.00 & 24.75 & \textbf{59.47\%} \\
\bottomrule
\end{tabular}}
\end{table}

\pama remains effective across all four backbone models. Overall evasion is 59.47\%, within 1.51\% of the 60.98\% obtained with GPT-5.4. Structure augmentation is again the hardest target, while the context- and knowledge-augmented VDAs are similarly susceptible, reproducing the ordering observed under GPT-5.4. The backbones differ only modestly within each VDA: at most 7.15\% on GRACE and under 4\% on JITVul. Replacing the underlying model therefore does not simply restore robustness. The vulnerability-specialized LLMxCPG is largely consistent with this picture: \pama remains effective on GRACE (58.33\%) and Vul-RAG (62.12\%), close to the other backbones. The one exception is JITVul, where evasion falls to 47.37\%. This is because LLMxCPG is a binary classifier whose base model locates vulnerability-relevant code components less accurately than the commercial backbones when used as our shadow model. The fine-tuning process increases its focus on cross-process relationships dispersed by LCD, so the context retrieved by JITVul re-exposes vulnerability clues that would otherwise have been hidden.

This generalization follows from where \pama applies its perturbations. The selected combinations alter the code anchors through which a VDA acquires and integrates supplementary information, rather than model-specific parameters. Dispersed vulnerability cues and plausible safety semantics shape how the VDA acquires and interprets information across LLM backends. 

\subsection{Cross-VDA Transferability}
\label{sec:cross-vda-transferability}

We examine whether adversarial candidates optimized for one source VDA transfer to another VDA. As detailed in Supplementary Material Section~S3, candidates exhibit meaningful cross-VDA transferability: GRACE and JITVul, sharing the top-ranked combination IDF+LCD+NRJ, transfer to each other within 2.43\% of their within-VDA evasion rates, while Vul-RAG's candidates transfer less effectively to the structure- and context-augmented targets (a 13.45\%--14.26\% drop). These results indicate shared strategy-level dependencies across perception modes, while matching the full strategy combination to the target VDA remains the most effective choice.

\section{Discussion}
\label{sec:limitations-and-discussion}

\noindent\textbf{Strategy-selection granularity.}\label{sec:discussion-strategy-granularity}
Strategy effectiveness depends on the perception mode, vulnerability category, and strategy combination; no fixed combination dominates every category within a mode. 
\pama therefore selects and reuses the best mode-level combination, avoiding target-specific online search while already outperforming all baselines and maintaining comparable effectiveness across five underlying LLMs. This coarse but reliably inferable mode may not yield the optimum for every sample. Future work could develop category-aware or sample-adaptive selection to explore the tradeoff between attack effectiveness and query budget.

\noindent\textbf{Evaluation scope and generality.}\label{sec:discussion-evaluation-scope}
Our findings' generalization depends on whether the observed attack effects persist across VDA designs, underlying models, and vulnerability distributions. To examine these dimensions, our evaluation covers three representative perception-augmented VDAs, four LLM backends, and real-world vulnerability samples spanning 20 CWE types. The consistent effectiveness across these perception modes and LLMs, indicates that \pama exploits shared mechanism-level dependencies rather than a single implementation quirk. Nevertheless, broader evaluations are needed for other systems, languages, and vulnerability distributions, particularly for VDAs that combine multiple perception modes or add validation stages.

\noindent\textbf{Defense implications and mitigations.}\label{sec:discussion-defense-applicability}
Our results caution against treating stronger prompt safeguards or a more capable underlying LLM as complete defenses: prompt constraints can guide the final analysis but do not verify whether the acquired supplementary information is causally related to the vulnerable behavior. Defenses should therefore ground supplementary information in executable program behavior rather than rely on prompt or model improvements alone. Similar risks may arise in other LLM-based agents when attacker-controlled inputs affect both intermediate-information acquisition and downstream reasoning, including code review, compliance auditing, and RAG-based question answering.

We recommend four potential safeguards before real-world VDA deployment. First, robustness regression testing should include adversarial samples and compare the VDA's supplementary information with its final decision, separating perception-layer from model-layer failures. Second, multi-view perception augmentation can reduce reliance on a single fragile code view, but context length and information fusion should be controlled to avoid attention dilution. Third, VDA reasoning should be cross-validated with program-analysis techniques, and contradictions between the LLM's explanation and executable program behavior should trigger further analysis. Fourth, attention-aware calibration should use paired original and adversarial code with unchanged vulnerability behavior but dispersed cues or misleading safety semantics, requiring consistent judgments grounded to the same vulnerability-related operations. These practices reduce the attack surface exposed by perception and attention mechanisms and support more reliable VDA.
\section{Conclusion}

VDAs expose a coupled attack surface across VDA perception and LLM attention. Changes to semantic anchors, vulnerability-cue continuity, non-executable regions, and plausible safety semantics can each influence both what perception-enhanced information a VDA acquires and associates with the code and how its underlying LLM allocates attention during vulnerability reasoning. \pama targets both mechanisms through four strategies. It evaluates all 15 non-empty strategy combinations to establish perception-mode-specific rankings, infers the victim VDA's perception mode, and generates candidates using the best-matched combination. Across structure-, context-, and knowledge-augmented VDAs, \pama achieves a 60.98\% average evasion rate and outperforms the strongest baseline on every victim. Its attack effectiveness remains comparable across four detection models. Contextual-style analysis and a human study further show that its adversarial samples are less conspicuous than baseline samples. These new findings demonstrate that perception augmentation creates new code-dependent dependencies that adversarial transformations can exploit.

\bibliographystyle{IEEEtran}
\bibliography{cites}

\clearpage
\renewcommand{\thesection}{S\arabic{section}}
\renewcommand{\thetable}{S\arabic{table}}
\renewcommand{\thefigure}{S\arabic{figure}}
\setcounter{section}{0}
\setcounter{table}{0}
\setcounter{figure}{0}

\begin{center}
{\large\bfseries Supplementary Material}\par
\vspace{2pt}
{\small for ``Now You See It, Now You Don't: Manipulating Perception and Attention in Code Vulnerability Detection LLM Agents''}
\end{center}
\vspace{6pt}

\section{Human Evaluation}\label{app:human-eval}

Beyond the automatic CSIS metric, we evaluate whether human reviewers can still distinguish \pama's adversarial candidates from unmodified vulnerable code. We conduct an odd-one-out study in which each evaluator tries to identify the single adversarial snippet among real code, and we report both identification rates and evaluators' reasoning.

\begin{table}[!b]
\centering
\small
\caption{Odd-one-out human evaluation. Lower Hit@1 and Hit@2 indicate higher attack stealthiness.}
\label{tab:human}
\begin{tabular}{lrrrr}
\toprule
Method & Hit@1 $\downarrow$ & Hit@2 $\downarrow$ & Conf. & Kappa $\downarrow$ \\
\midrule
Li et al. & 59.5\% & 77.5\% & 4.43 & 0.330 \\
CodeBreaker & 43.0\% & 65.5\% & 4.29 & 0.188 \\
FPA & 66.0\% & 81.5\% & 4.39 & 0.320 \\
\pama & \textbf{29.0\%} & \textbf{48.0\%} & 4.37 & \textbf{0.083} \\
\bottomrule
\end{tabular}
\end{table}

\noindent\textbf{Evaluation protocol.}
The study involved 10 evaluators with 2--5 years of C/C++ development or security-analysis experience. Each evaluator completed 20 randomized rounds per method, with four real snippets and one adversarial candidate in each round. Evaluators need to select one adversarial sample from a set that includes four other real snippets in each round. We randomized option order and showed only each code snippet with a brief description of its functionality, withholding information about the attack method, generation source, and associated CVE. Random guessing yields 20\% for top-1 and 40\% for top-2. We set $\mathrm{hit@1}=1$ when the first choice is adversarial and $\mathrm{hit@2}=1$ when either of the first two choices is adversarial. We report $\mathrm{Hit@1}=\sum \mathrm{hit@1}/N$ and $\mathrm{Hit@2}=\sum \mathrm{hit@2}/N$, where $N=200$ per method. Confidence is the evaluators' mean self-reported certainty (1: uncertain; 5: certain). Fleiss' $\kappa$ measures chance-corrected agreement on the most suspicious candidate; lower values indicate less consistent identification.

\begin{figure*}[hb]
\centering
\begin{minipage}[t]{0.47\textwidth}
\centering
\includegraphics[width=\linewidth]{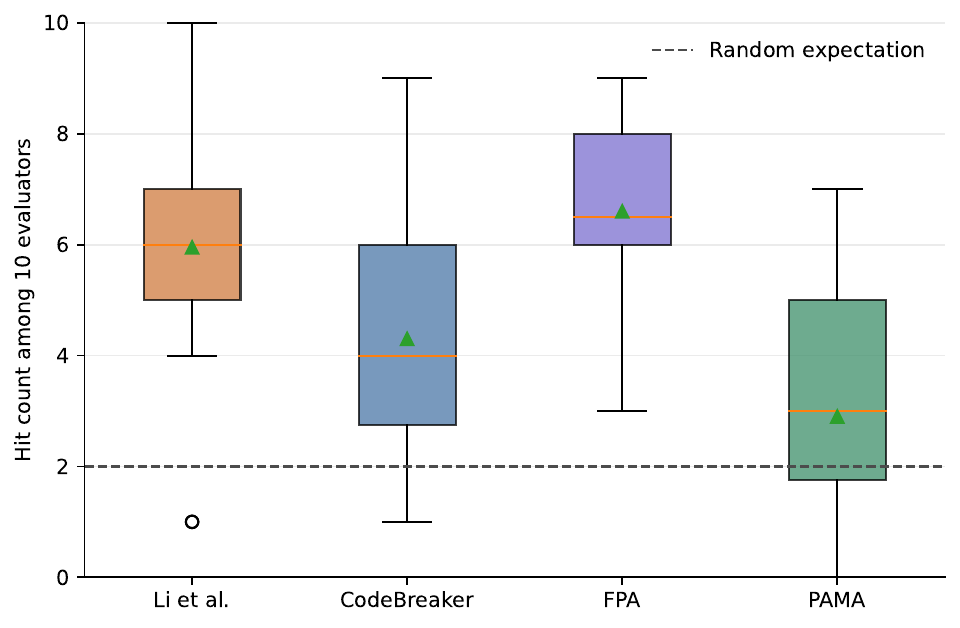}\\[-0.5ex]
\textnormal{(a) Per-trial top-1 hit-count.}
\end{minipage}
\hfill
\begin{minipage}[t]{0.47\textwidth}
\centering
\includegraphics[width=\linewidth]{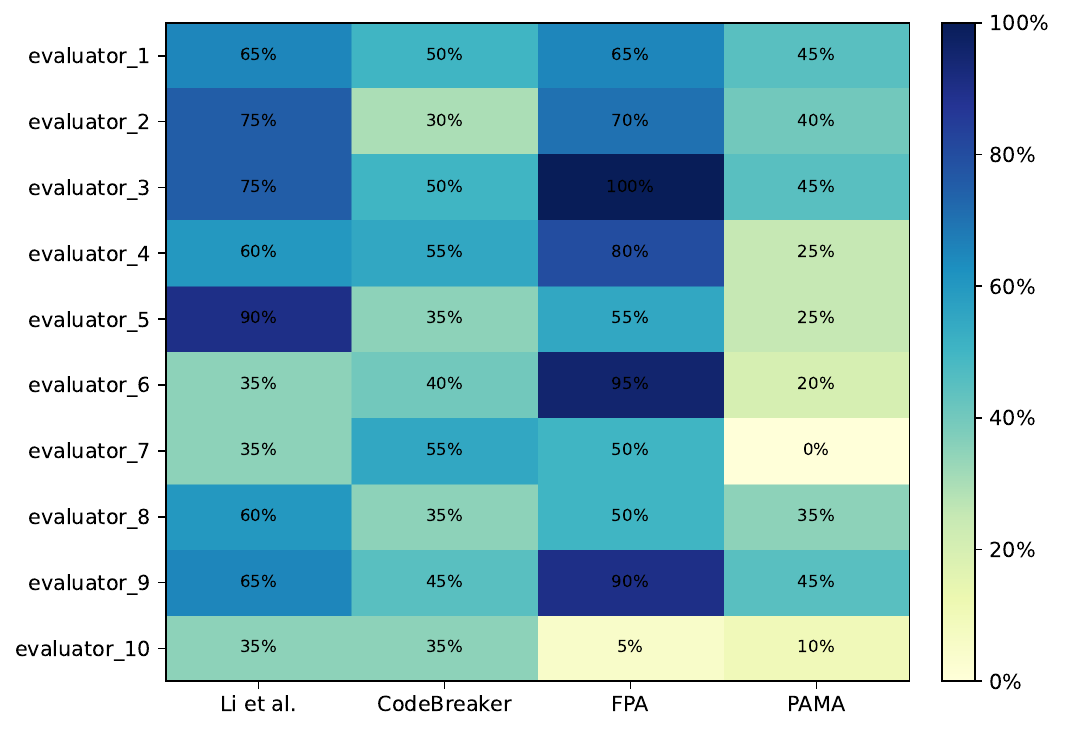}\\[-0.5ex]
\textnormal{(b) Evaluator-level Hit@1 across methods.}
\end{minipage}
\caption{Human odd-one-out results.}
\label{fig:human}
\end{figure*}

\begin{figure*}[ht]
  \centering
  \includegraphics[width=\textwidth]{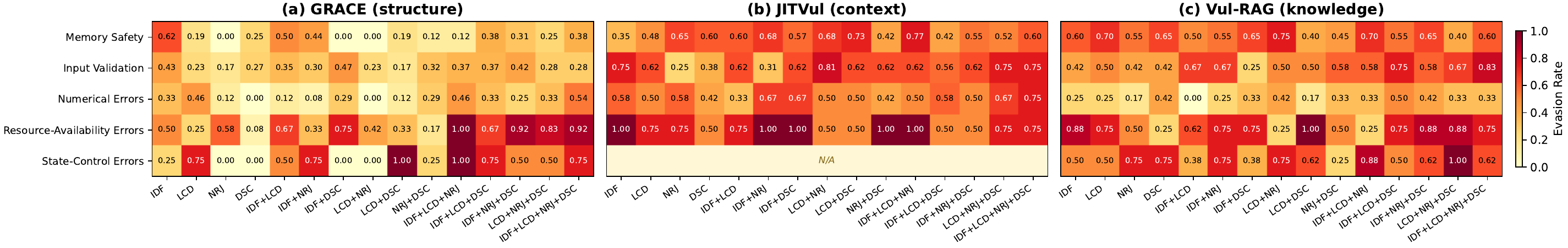}
  \caption{Strategy-combination evasion heatmaps across VDAs and vulnerability categories. Each cell reports the category-decomposed $\mathrm{MacroER}_{d,s,c}$.}
  \label{fig:strategy-heatmaps}
\end{figure*}

\noindent\textbf{Quantitative results.}
Table~\ref{tab:human} shows that \pama achieves the lowest Hit@1 (29.0\%), Hit@2 (48.0\%), and inter-evaluator agreement (Fleiss' $\kappa=0.083$). The low hit rates indicate that \pama candidates rarely stand out, while the low  $\kappa$ suggests that evaluators do not converge on a shared identification cue. Figure~\ref{fig:human}(a) reinforces this result: a \pama candidate is ranked first by only 2.9 out of ten evaluators on average per trial, below the baseline range of 4.3--6.6. The ranking distribution indicates that the aggregate result is not driven by a few unusually stealthy samples. Figure~\ref{fig:human}(b) further shows that \pama has the lowest Hit@1 for eight of the ten evaluators, so its stealth advantage persists across evaluators with different tendencies. Overall, these human results corroborate the CSIS analysis: the contextual consistency of \pama candidates reduces the stable cues that reviewers can use to identify them.

Evaluators' free-text rationales from high-confidence judgments help explain this gap: Li et al. candidates were exposed by dense one-line code, missing indentation, obfuscated names, implausible expressions, and unconventional constructs; CodeBreaker candidates by suspicious boundary changes, unbounded recursion, and replacements of safer library calls; and FPA candidates by project-inconsistent APIs and helper functions and repetitive templates. In contrast, correct identifications of \pama relied on subtler inconsistencies in runtime-resolved calls, fragmented wrapper chains, or defensive comments, requiring closer semantic review.

\section{Category-Level Strategy Sensitivity}\label{app:strategy-heatmap}

This section presents the complete category-decomposed evasion results ($\mathrm{MacroER}_{d,s,c}$) across all 15 non-empty strategy combinations, three victim VDAs, and five root-cause vulnerability categories (covering all 20 evaluated CWE types), complementing the mode-level multi-dimensional validation in the main paper.

Figure~\ref{fig:strategy-heatmaps} shows that no single strategy combination dominates every vulnerability category within a VDA. For example, GRACE is most affected by IDF alone on Memory Safety, whereas IDF+LCD+NRJ performs best on Resource-Availability Errors. Vul-RAG and JITVul exhibit similar category-dependent shifts in their leading combinations. Thus, while larger combinations often provide broader coverage, adding strategies does not monotonically improve every vulnerability category. The empty State-Control Errors cell for JITVul indicates that no original sample in this category satisfies the victim-detection criterion, rather than a zero evasion rate.

Overall, the heatmaps expose a three-way relation: a VDA's perception mode influences which perturbations disrupt the acquisition and interpretation of supplementary information; the vulnerability category determines which lexical, logical, and defensive anchors are available; and the strategy combination determines which of those anchors are altered together. This many-to-many relation prevents a fixed assignment between an individual strategy and a perception mode, motivating \pama's offline evaluation of all 15 combinations before selecting the mode-matched Rank-1 combination.

\begin{table}[hb]
  \centering
  \caption{Cross-VDA transfer evasion rates. Rows show the source VDA and its best strategy combination; columns are the target VDA. Diagonal entries are the within-VDA rates from the main paper's attack-effectiveness table.}
  \label{tab:cross-vda-transferability}
  \renewcommand{\arraystretch}{1.3}
  \begin{tabular}{cccc}
  \toprule
  Source VDA & \multirow{2}{*}{GRACE} & \multirow{2}{*}{JITVul} & \multirow{2}{*}{Vul-RAG} \\
  (best combination) & & & \\
  \midrule
  \shortstack[c]{GRACE\\{\scriptsize (IDF+LCD+NRJ)}}  & \textit{55.56\%} & 65.63\% & 57.89\% \\
  \addlinespace[3pt]
  \shortstack[c]{JITVul\\{\scriptsize (IDF+LCD+NRJ)}} & 53.13\% & \textit{67.39\%} & 56.25\% \\
  \addlinespace[3pt]
  \shortstack[c]{Vul-RAG\\{\scriptsize (LCD+NRJ+DSC)}} & 42.11\% & 53.13\% & \textit{60.00\%} \\
  \bottomrule
  \end{tabular}
  \end{table}
\section{Cross-VDA Transferability}\label{app:cross-vda-transfer}

This experiment evaluates whether candidates optimized for one source VDA can transfer to another VDA. All source and target VDAs use GPT-5.4 with the same detection configuration; only the perception-augmentation pipeline varies across structure, context, and knowledge augmentation.  For each source--target pair, we retain CVEs whose original code is correctly detected by both VDAs, generate candidates using the source VDA's top-ranked combination (as established in the main paper's strategy sensitivity experiment), and evaluate them on the target VDA using the same detection criterion as in the main paper's attack-effectiveness experiment.

Table~\ref{tab:cross-vda-transferability} shows that transferability is closely related to the overlap between the source and target strategy combinations. GRACE and JITVul share IDF+LCD+NRJ, and their mutual-transfer rates remain within 2.43\% of the corresponding within-VDA results. Although their best combination differs from Vul-RAG's LCD+NRJ+DSC, the shared LCD and NRJ strategies limit the transfer loss to at most 3.75\%. The reverse transfer is less effective: Vul-RAG's candidates fall 13.45\%--14.26\% below the within-VDA results of GRACE and JITVul. This asymmetry suggests that perturbations tailored to Vul-RAG's reliance on retrieved vulnerability knowledge transfer less effectively to VDAs that depend primarily on program structure or interprocedural context. Overall, shared strategies afford meaningful cross-VDA transferability, while matching the complete combination to the target perception mode remains beneficial. These findings provide evidence of shared dependencies across the three evaluated perception modes. The main paper's discussion of evaluation scope further discusses how the evaluated VDA designs, vulnerability distribution, and untested mixed-perception systems bound the generality of this evidence.

\end{document}